\documentclass[aps,reprint,onecolumn,12pt,notitlepage]{revtex4-2}
\usepackage[T1]{fontenc}

\usepackage[dvipsnames]{xcolor}
\usepackage{hyperref}
\hypersetup{
  breaklinks=true,
  colorlinks=true,
  allcolors=BlueViolet,
}

\usepackage{graphicx}
\graphicspath{{./figures/}} 
\usepackage[export]{adjustbox} 

\usepackage{amsmath,amssymb,braket}
\usepackage{stmaryrd}
\newcommand{\params}[1]{\llbracket #1 \rrbracket}
\usepackage{booktabs}
\usepackage{tikz}

\newcommand{\F}{\mathbb{F}}
\newcommand{\R}{\mathcal{R}}

\usepackage{amsthm}

\newcommand{\abs}[1]{\lvert#1\rvert}

\newcommand{\twolines}[2]{{\renewcommand{\arraystretch}{0.75}
    \begin{tabular}[c]{@{}c@{}}#1\\#2
\end{tabular}}}

\usepackage[inline]{enumitem}
\setlist{nosep}

\usepackage[capitalize]{cleveref}

\theoremstyle{definition}
\newtheorem{theorem}{Theorem}
\newtheorem{lemma}[theorem]{Lemma}
\newtheorem{proposition}[theorem]{Proposition}
\newtheorem{corollary}[theorem]{Corollary}
\newtheorem{definition}{Definition}
\newtheorem{algorithm}{Algorithm}
\usepackage{tcolorbox}
\usepackage{needspace}
\tcbuselibrary{breakable,skins}
\definecolor{resultback}{HTML}{EAF1FA}
\definecolor{algback}{HTML}{FAF4E3}
\tcbset{
  defbox/.style={breakable,colback=black!5},
  resultbox/.style={breakable,colback=resultback},
  algbox/.style={breakable,colback=algback},
}
\tcolorboxenvironment{theorem}{resultbox}
\tcolorboxenvironment{lemma}{resultbox}
\tcolorboxenvironment{proposition}{resultbox}
\tcolorboxenvironment{corollary}{resultbox}
\tcolorboxenvironment{definition}{defbox}
\tcolorboxenvironment{algorithm}{algbox}
\tcolorboxenvironment{proof}{blanker,breakable,parbox=false,left=3mm,borderline west={0.6pt}{0pt}{black!35}}

\makeatletter
\def\l@f@section{\addpenalty{\@secpenalty}\addvspace{0.5em plus\p@}}
\makeatother

\definecolor{mplblue}{HTML}{1F77B4}
\definecolor{mplred}{HTML}{D62728}

\definecolor{newcolor}{HTML}{0050B4}

\begin{document}

\title{The Bootstrap decoder for logical \texorpdfstring{$\mathrm{SU}(2)$}{SU(2)} gates in transversal quantum architectures}
\author{Michael A. Perlin}
\email{michael.perlin@jpmchase.com}
\author{Yuwei Jin}
\affiliation{Global Technology Applied Research, JPMorganChase, New York, NY 10017, USA}

\begin{abstract}
  Single-qubit $\mathrm{SU}(2)$ gates are ubiquitous in quantum algorithms.
  Synthesizing a fault-tolerant $\mathrm{SU}(2)$ gate from a Clifford+$T$ gate set requires decoding $T$-gate injections in real time.
  We present the Bootstrap decoder for a logical $\mathrm{SU}(2)$ gate in a transversal quantum architecture based on self-dual codes.
  Bootstrap builds on an ``inner'' minimum-weight code-capacity decoder that corrects all Pauli errors up to weight $t$ on a single code block.
  A ``flip uniqueness'' property guarantees that all Pauli faults that (a) are consistent with the recently measured syndromes and (b) contain at most $t$ errors in every $O(\log t)$ consecutive injections imply the same logical flip.
  Bootstrap determines this flip from $O(t^{1.45})$ queries to the inner decoder, or raises an erasure flag when it finds that no such fault exists.
  Bootstrap can thereby serve as the first stage of a hierarchical decoder.
  Our work enables near-term implementations of logical $\mathrm{SU}(2)$ gates in quantum architectures based on trapped ion and neutral atom hardware (Omanakuttan et al., \href{https://arxiv.org/abs/2612.27134}{arXiv:2612.27134}).
\end{abstract}

\maketitle

\clearpage
\begingroup\linespread{1.35}\selectfont\tableofcontents\endgroup
\clearpage

\section{Introduction}
\label{sec:intro}

There has been tremendous experimental progress in the last few years towards universal fault-tolerant quantum computing.
Quantum memories have suppressed logical errors with growing code distance on superconducting qubits~\cite{acharya2023suppressing, acharya2025quantum}, and have operated below threshold on neutral atoms~\cite{bluvstein2026fault} and trapped ions~\cite{lavasani2026quantum}.
Logical magic states have been prepared by cultivation~\cite{rosenfeld2026magic, liao2026magic}, distillation~\cite{rodriguez2025experimental}, and code switching~\cite{daguerre2025experimental}.
Logical gates have been demonstrated with transversal gates and lattice surgery~\cite{postler2022demonstration, bluvstein2024logical, lacroix2025scaling, huang2026continuousangle, wang2026superconducting}.
These components have enabled the execution of algorithmic primitives such as the quantum Fourier transform~\cite{mayer2024benchmarking} and of full quantum algorithms built from fault-tolerant components~\cite{perlin2026faulttolerant}, though below-breakeven execution of error-corrected quantum algorithms or algorithmic primitives remains out of reach.
A key bottleneck to achieving below-breakeven execution of quantum algorithms is the fault-tolerant \emph{composition} of fault-tolerant components, which generally requires real-time decoding of composite logical primitives.

Single-qubit rotations are building blocks of algorithmic primitives such as quantum signal processing and Hamiltonian simulation~\cite{low2017optimal}.
While the Eastin-Knill theorem~\cite{eastin2009restrictions} rules out a universal set of transversal logical gates, in a Clifford+$T$ gate set arbitrary $R_Z$ and $\mathrm{SU}(2)$ gates can be synthesized to precision $\epsilon$ using $O(\log1/\epsilon)$ $T$ gates~\cite{selinger2012efficient, ross2016optimal, kliuchnikov2023shorter, hao2026reducing}.
The bulk of these synthesized gates can, in turn, be written as a sequence of $T$-gate injections~\cite{gidney2025factor, hao2025compilation}, whose execution requires decoding logical measurements at runtime to determine the placement of feedforward $S$ and Pauli gates.
In CSS codes that are self-dual with equivalent logical operators (i.e., SWEL codes)~\cite{tansuwannont2025clifford, perlin2026quantum}, such as the Steane code and larger color codes, feedforward $S$ gates can be implemented transversally.

Real-time decoding of a $T$-gate injection sequence in a transversal architecture poses several challenges.
First, feedforward $S$ gates make the detector error model (DEM) that defines the decoding problem at each injection depend on earlier logical measurement outcomes, nominally requiring the DEM for each decoder query to be assembled in real time~\cite{wu2024lego, kliuchnikov2026composing}.
Second, transversal gates can spread errors from one code block to another, so decoding the measurements of each code block independently can reduce the circuit distance~\cite{bluvstein2024logical, beverland2024fault}, and preserving the circuit distance generally requires correlated decoding across multiple measurement rounds~\cite{cain2024correlated, zhou2025lowoverhead, cain2025fast, serraperalta2026decoding, turner2025scalable}.
Finally, decoding must keep pace with the quantum computation~\cite{ryan2021realization, barber2025realtime, yang2026realtime}.
To this end, window and modular decoders split a long computation into manageably sized regions that can be decoded in real time~\cite{skoric2023parallel, bombin2023modular, oberoi2026adapt}.
In Clifford circuits, these windows can be decoded in parallel.
The feedforward gates of non-Clifford circuits, however, require each logical outcome to be decoded before the next gate, so the windows of an injection sequence must be decoded sequentially in real time to advance the quantum computation~\cite{viszlai2024predictive}.

A much simpler decoder suffices for Steane-type and Knill error correction that teleports a logical qubit to a new code block: in this case, a code-capacity decoder preserves the circuit distance under circuit-level noise~\cite{murphy2026simplified}.
A $T$-gate injection sequence structurally resembles Knill error correction, but its feedforward $S$ gates mix the $X$ and $Z$ sectors of a CSS code.
For example, physical $S$ gates convert a two-qubit $X\otimes Z$ error of weight one within each sector into a $Y\otimes Z=(X\otimes I)\cdot(Z\otimes Z)$ error of higher weight within one of the sectors.
Decoding the syndrome of each code block on its own can therefore give an incorrect logical correction, and a distance-preserving decoder must also use the syndromes from past measurements.

In this work, we present the Bootstrap decoder for a logical $\mathrm{SU}(2)$ gate in a transversal quantum architecture based on self-dual codes.
At its core, Bootstrap builds on an ``inner'' minimum-weight code-capacity decoder that corrects all Pauli errors up to weight $t$ on a single code block.
A ``flip uniqueness'' property guarantees that the syndromes of the last $O(\log t)$ $T$-gate injections determine the logical flip of a measurement whenever the offending fault has at most $t$ errors in every window of $O(\log t)$ consecutive injections.
Bootstrap determines this flip from only
\begin{enumerate}[label=(\alph*)]
  \item $t^{O(\log t)}$ bits of read-only memory, computed in advance of the quantum computation;
  \item  the placement of the feedforward $S$ gates in the last $O(\log t)$ $T$-gate injections, determined in real time; and
  \item $O(t^{\log_\varphi2})$ queries to the inner decoder at sums of recently measured syndromes, where $\varphi=(1+\sqrt5)/2$ is the golden ratio and $\log_\varphi2\approx1.4404$.
\end{enumerate}
Logical measurements whose flip Bootstrap cannot determine can be handed off to a slower decoder, as in hierarchical decoding~\cite{delfosse2020hierarchical, ravi2023better, chamberland2023techniques, smith2023local}.
A variant of Bootstrap that searches for sparse faults compatible with recently measured syndromes was used for the $T$-gate injection sequences of a companion hardware experiment~\cite{omanakuttan2026magic}.

We begin in \cref{sec:model} by constructing a DEM for the $T$-gate injection sequence of a synthesized $\mathrm{SU}(2)$ gate, and writing explicit formulas relating its errors, syndromes, and logical flips.
In \cref{sec:uniqueness}, we state the flip uniqueness property of this DEM, and discuss its implications for any distance-preserving decoder that reads the syndromes of recently measured code blocks.
We describe the Bootstrap decoder itself in \cref{sec:decoder}, together with its search variant and fallback decoders for hierarchical decoding.
Finally, we check numerically that Bootstrap preserves the circuit distance of a $T$-gate injection sequence for two small codes in \cref{sec:sim}, and discuss Bootstrap's limitations and future directions in \cref{sec:discussion}.

\subsection{Notation}
\label{sec:notation}

Throughout this work, we consider a self-dual $\params{n,1,d}$ code, which corrects all Pauli errors up to weight $t=\lfloor\frac{d-1}{2}\rfloor$.
We denote the parity check matrix of this code by $H\in\F_2^{r\times n}$, and the support of its logical operator by $L\in\F_2^n$, where $\F_2$ denotes the binary field with addition modulo 2.
Specifically, each row of $H$ indicates the support of both a Pauli $X$ and a Pauli $Z$ stabilizer, and $L$ indicates the support of both a logical $X$ operator and a logical $Z$ operator, such that $HL=0$ and $L\cdot L=1$.
The weight $\abs{y}$ of a vector $y\in\F_2^n$ is its number of nonzero entries.
For a subset $I$ of a finite set $S$, the indicator vector $\chi_I\in\F_2^S$ has entry $1$ at each element of $I$ and $0$ at every other element of $S$.

\section{The \texorpdfstring{$T$}{T}-gate injection sequence}
\label{sec:model}

In this section, we write a synthesized $\mathrm{SU}(2)$ gate as a chain of transversal $T$-gate injections and construct a detector error model (DEM) for the resulting \emph{$T$ sequence} with \texttt{Stim}~\cite{gidney2021stim} in \cref{sec:dem}, and we derive explicit formulas relating its errors, syndromes, and logical flips in \cref{sec:propagation}.

\subsection{The detector error model}
\label{sec:dem}

A single-qubit $\mathrm{SU}(2)$ gate $U$ can be approximated by a pair of single-qubit Clifford gates $C_\mathrm{I}$ and $C_\mathrm{F}$ sandwiching an alternating-basis $T$-gate sequence, as
\begin{align}
  U \approx C_\mathrm{F} \cdots T_Z^\pm T_X^\pm T_Z^\pm T_X^\pm C_\mathrm{I},
\end{align}
parametrized by a choice of exponents for the $T_Z = T = R_Z(\frac{\pi}{4})$ and $T_X = R_X(\frac{\pi}{4})$ gates.
A single $T$ gate can be injected with the gadget~\cite{gottesman1999quantum, bravyi2005universal}
\begin{align}
  \includegraphics[valign=c]{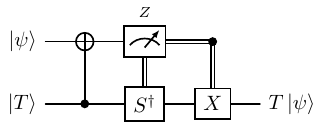},
\end{align}
where $\ket\psi$ is an arbitrary single-qubit state.
A $T^{-1}$ gate can be injected identically by changing the classical condition for the feedforward $S^\dag$ gate, from a 1-control to a 0-control.
We keep the classical conditions for feedforward $S^\dag$ gates arbitrary in this section.
Expanding $T_X = H T H$, an alternating $T_X/T_Z$ gate sequence can be written as a 1-dimensional chain of $T$ injections linked by $H$ gates,
\begin{align}
  \includegraphics[valign=c]{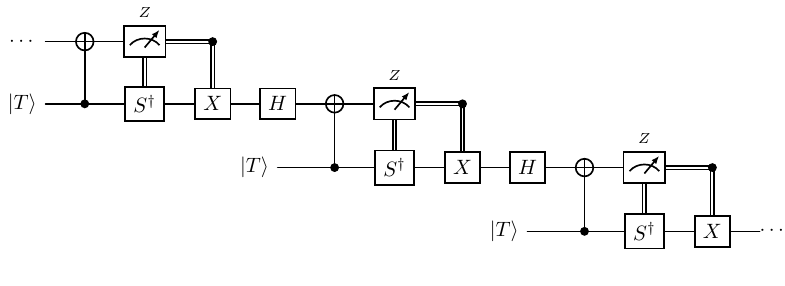}.
\end{align}
By pushing forward the Hadamard and feedforward gates, we can write this circuit in the form
\begin{align}
  \label{eq:t_seq_simp}
  \includegraphics[valign=c]{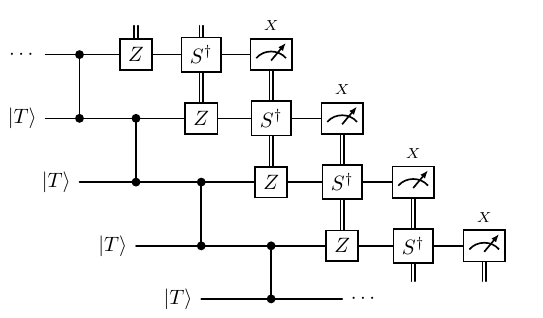},
\end{align}
where the outcome of each logical $X$-basis measurement determines the placement of an $S^\dag$ gate prior to the next measurement, and a $Z$ gate (which can be tracked in software) prior to the measurement after that.
We consider a transversal architecture in which each horizontal wire in \cref{eq:t_seq_simp} corresponds to the logical qubit of a self-dual $\params{n,1,d}$ code.
Every logical gate in this circuit is transversal: a logical CZ gate applies physical CZ gates between corresponding qubits of two code blocks, a logical $S^\dag$ gate applies a physical $S$ or $S^\dag$ gate to each qubit, and a logical $X$-basis measurement measures every qubit in the $X$ basis.
To build a DEM for the circuit in \cref{eq:t_seq_simp}, we need to identify suitable detectors, choose a noise model, and define the logical observables that we are decoding.

Identifying suitable detectors is straightforward: they are simply the $X$-type stabilizers that are measured in \cref{eq:t_seq_simp}.
The choice of noise model is complicated by the presence of logical $\ket{T}$ states, whose preparation generally requires non-Clifford gates and may additionally involve feedforward operations or post-selection.
We can circumvent these challenges by considering a noise model in which a noiseless logical $\ket{T}$ state is followed by a Pauli channel $\mathcal{E}$.
Additionally allowing for noisy CZ gates, indicated by a red star, we arrive at a noisy circuit of the form
\begin{align}
  \label{eq:t_seq_err}
  \includegraphics[valign=c]{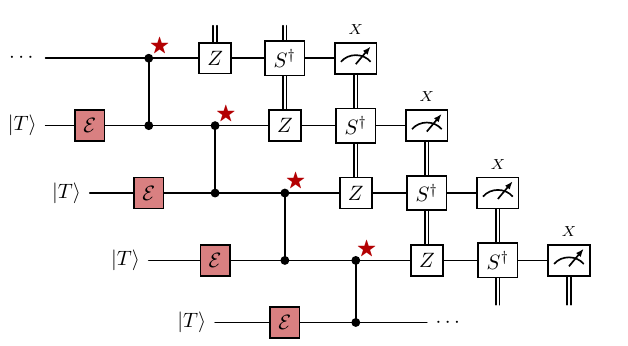}.
\end{align}
Specifically, we consider a ``CSS code-capacity'' Pauli channel $\mathcal{E}$ that allows all single-qubit Pauli errors and two-qubit $X\otimes Z$ errors to occur with some independent, identically distributed probability $p\ll1$.
We also append a two-qubit depolarizing channel of total probability $p$ to every physical CZ gate in \cref{eq:t_seq_err}.
The channel $\mathcal{E}$ allows for all Pauli error mechanisms of weight at most one within each $X$ and $Z$ sector.
We need not include measurement errors separately: a flipped $X$-basis outcome is equivalent to a Pauli $Z$ error immediately before the measurement, such as the single-qubit $Z$ errors in $\mathcal{E}$.
Since the code has distance $d$, all combinations of up to $t$ error mechanisms in $\mathcal{E}$ are correctable, and at least $d$ error mechanisms in $\mathcal{E}$ are required for an undetectable logical error.
The purpose of $\mathcal{E}$ is to list all primitive Pauli error mechanisms that we want a decoder to handle in this work; a noise model derived from a physical circuit that prepares $\ket{T}$ may have other error mechanisms, such as non-Pauli and correlated errors on a prepared code block~\cite{takada2026exact, simsek2026fast}.

Finally, we need to define the observables that we are decoding.
The circuit in \cref{eq:t_seq_err} is translationally invariant along the chain of code blocks, so it suffices to consider only the last logical operator measured in \cref{eq:t_seq_err}.
It is convenient to adopt the formalism of circuit observables used by \texttt{Stim}, for which observables must be deterministic in the absence of noise.
However, the logical operators measured in \cref{eq:t_seq_err} are truly (quantumly) random variables.
To obtain a deterministic observable, we can multiply a logical Pauli $X$ supported on the final measurement round in \cref{eq:t_seq_err} by the back-propagation of this Pauli through the circuit, thereby obtaining a spacetime observable whose logical support is indicated by the blue boxes in the following circuit:
\begin{align}
  \includegraphics[valign=c]{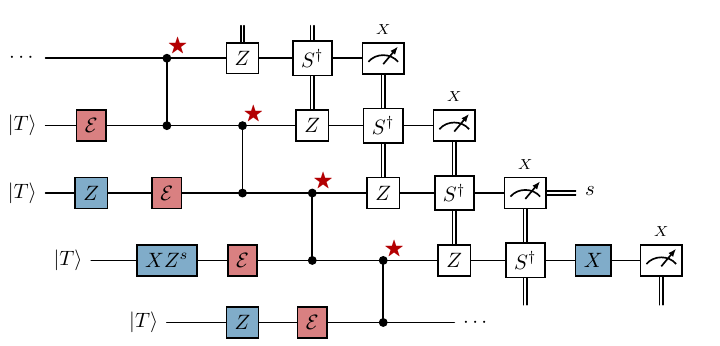}.
  \label{eq:t_seq_obs}
\end{align}
Here $s = 1$ iff the logical $S^\dag$ gate preceding the last measurement in \cref{eq:t_seq_obs} is applied, and $s = 0$ otherwise.
The factor $Z^s$ arises from back-propagating the logical $X$ on the right side of \cref{eq:t_seq_obs} through its preceding $S^\dag$ gate, which turns $X$ into $Y \propto X Z$.

The deterministic observable in \cref{eq:t_seq_obs} allows us to construct a DEM with \texttt{Stim}, after two adjustments.
First, \texttt{Stim} cannot represent the non-Clifford circuit that prepares $\ket{T}$, so we replace $\ket{T}$ by $\ket{+}$.
Every other operation in \cref{eq:t_seq_obs} is Clifford, so a Pauli error flips the same detectors and observables with either state.
Moreover, the logical $X$-basis outcomes are uniformly random and independent with either $\ket{T}$ or $\ket{+}$, so neither the DEM nor the measurement statistics change when replacing $\ket{T} \to \ket{+}$.
Second, \texttt{Stim} does not allow for classically controlled $S^\dag$ gates, and the observable of \cref{eq:t_seq_obs} depends on earlier decoded outcomes.
However, these outcomes, and with them the placement of feedforward $S^\dag$ gates, are known by the time of the last measurement in \cref{eq:t_seq_obs}, so \texttt{Stim} can build the DEM for that measurement from a circuit with static (uncontrolled) gates and a fixed observable.

\subsection{Error propagation}
\label{sec:propagation}

We now consider how errors propagate through the circuit in \cref{eq:t_seq_obs}.
We view this circuit as a one-dimensional chain of code blocks, and label its code blocks by consecutive integers $k=0,1,2,\ldots$ along the chain, starting with the code block that holds the input state to the $T$ sequence.
We refer to the terminal $X$-basis measurement of code block $k$ as \emph{measurement round} $k$, or \emph{round} $k$ for short, and we let the bit $s_k\in\F_2$ indicate the presence of a feedforward logical $S^\dag$ gate on code block $k$, identically to the bit $s$ in \cref{eq:t_seq_obs}.
\begin{definition}[Errors and faults]\label{def:fault}
  An \emph{error mechanism}, or \emph{error}, is an individual event in a noise model, which applies a Pauli string at a specific location in a circuit.
  A \emph{fault} is a set of errors.
  There are two kinds of errors: \emph{single-block errors}, induced by $\mathcal{E}$ on a single code block after its preparation, and \emph{coupling errors}, induced by the CZ gate between two neighboring code blocks.
  A coupling error acts on both of these code blocks, even if its Pauli string is the identity on one of them.
\end{definition}

Since code blocks are measured in the $X$ basis, a fault affects measurements only through the Pauli $Z$ string that the fault leaves on measured code blocks, which we call the \emph{image} of the fault:
\begin{definition}[Images of a fault]\label{def:image}
  The \emph{image} of a fault $F$ at measurement round $k$ is the support $\zeta_k(F)\in\F_2^n$ of the $Z$ part of the Pauli string that $F$ leaves on code block $k$ when all its errors are propagated forward through the circuit to the measurement of this code block.
  We write $\zeta_k$ for $\zeta_k(F)$ when the fault $F$ is clear from context.
\end{definition}
The syndrome induced by a fault $F$ at measurement round $k$ is $H\zeta_k(F)$, and the logical flip induced by $F$ at this round is $L\cdot\zeta_k(F)$.
The goal of a decoder is to predict this logical flip from the syndromes measured at rounds $j\le k$.

Single-block and coupling errors pass through different CZ gates, so their Pauli $X$ parts reach images on different code blocks.
Single-block errors with Pauli $Z$ and Pauli $X$ supports $z_k,x_k\in\F_2^n$ on each code block $k$ induce the images $\zeta_k=z_k+s_kx_k+x_{k-1}+x_{k+1}$.
To unify the treatment of errors and express the images of every fault in this form, we replace each coupling error by single-block errors that
\begin{enumerate*}[label=(\alph*)]
\item have the same effect on the images of a fault, and
\item act on the same code blocks as the coupling error.
\end{enumerate*}
We call the resulting vectors $z_k$ and $x_k$ the effective $Z$ support and the effective $X$ support of an error on code block $k$.
\begin{definition}[Effective supports and signatures]\label{def:signatures}
  The \emph{effective $Z$ and $X$ supports} $z_k,x_k\in\F_2^n$ of an error are defined as follows.
  \begin{enumerate}[label=(\roman*)]
    \item\label{eff:single} A single-block error on code block $k$ adds the supports of its Pauli $Z$ and Pauli $X$ parts to $z_k$ and $x_k$, respectively.
    \item\label{eff:coupling} A coupling error on code blocks $k-1$ and $k$ adds
      \begin{itemize}
        \item the supports of its Pauli $Z$ parts to $z_{k-1}$ and $z_k$, respectively;
        \item the support of its Pauli $X$ part on code block $k-1$ to $z_{k-1}$ if $s_{k-1}=1$; and
        \item the support of its Pauli $X$ part on code block $k$ to both $x_k$ and $z_{k-1}$.
      \end{itemize}
  \end{enumerate}
  All other effective supports of an error are zero.
  The vectors $u_k=Hz_k\in\F_2^r$ and $v_k=Hx_k\in\F_2^r$ are the \emph{$Z$ and $X$ signatures} of an error at code block $k$.
  The effective supports and signatures of a fault are obtained by summing those of its errors.
\end{definition}
As advertised, effective supports reproduce the action of single-block errors on the images of a fault:
\begin{lemma}[Images in terms of effective supports]\label{lem:effective}
  Let $z_k$ and $x_k$ be the effective supports of a fault $F$ on code blocks $k\ge0$, and let $x_{-1}=0$.
  Then for every $k\ge0$,
  \begin{align}
    \label{eq:zeta}
    \zeta_k(F) = z_k + s_k x_k + x_{k-1} + x_{k+1}.
  \end{align}
\end{lemma}
\begin{proof}
  A single-block error satisfies \cref{eq:zeta} by construction.
  For a coupling error, \cref{eq:zeta} can be verified by propagating its Pauli $Z$ and Pauli $X$ parts forward through the circuit in \cref{eq:t_seq_err} and comparing the resulting images to those of single-block errors that have the same effective supports.
  A fault satisfies \cref{eq:zeta} because both sides of \cref{eq:zeta} are sums over its errors.
\end{proof}
Left-multiplying both sides of \cref{eq:zeta} by the parity check matrix $H$ yields the syndrome $\sigma_k$ induced by a fault in terms of its signatures:
\begin{align}
  \label{eq:syndrome}
  \sigma_k = u_k + s_k v_k + v_{k-1} + v_{k+1}.
\end{align}

If $s_k=1$, the feedforward $S^\dag$ gate turns a two-qubit $X\otimes Z$ error of ``CSS weight one'' on code block $k$ into the error $Y\otimes Z=(X\otimes I)\cdot(Z\otimes Z)$, whose $Z$ part has weight two.
Decoding $\sigma_k$ on its own can therefore give the wrong flip after a single error of $\mathcal{E}$, for example in a distance-three code in which this weight-two Pauli $Z$ error has the same syndrome as a weight-one Pauli $Z$ error with the opposite logical flip.
However, the $X$ part of the $X\otimes Z$ error also propagates through a CZ gate to code block $k-1$, so the $X$ signature $v_k$ of this error enters the previous syndrome $\sigma_{k-1}$ as well, by \cref{eq:syndrome}.
In this example, a decoder can identify the weight-one $X$ part of the error from $\sigma_{k-1}$, remove $v_k$ from $\sigma_k$, and identify the weight-one $Z$ part from the remainder, thereby obtaining the correct logical flip.
\cref{sec:uniqueness,sec:decoder} build on this observation to decode more general faults across multiple code blocks.

\section{Sparse faults and their logical flips}
\label{sec:uniqueness}

In this section, we consider the general problem of decoding a measurement round from the syndromes of recently measured code blocks.
We first motivate, in \cref{sec:sparse}, a precise notion of ``sparse'' faults, and define the geometry of decoding a measurement round.
We then state, in \cref{sec:theorem}, a flip uniqueness theorem: if a decoder reads the syndromes of sufficiently many recently measured code blocks, all sparse faults that reproduce these syndromes induce the same logical flip.
This theorem plays the same role for the $T$ sequence as the fact that a code of distance $d$ corrects all Pauli errors up to weight $t$.
Finally, \cref{sec:warmup} describes the warm-up injections that meet the assumptions of the theorem at the first measurement rounds.

\subsection{Decoding geometry and sparse explanations}
\label{sec:sparse}

\begin{figure}
  \centering
  \begin{tikzpicture}[x=1.28cm,y=0.9cm,>=stealth]
    \foreach \x/\lab in {1/a,2/{a+1},3/{\cdots},4/{m-1},5/m} {
      \draw[fill=mplblue!10] (\x,-.15) rectangle +(0.85,.50);
      \node at (\x+.425,.1) {$\lab$};
    }
    \foreach \x/\lab in {0/{a-1},6/{m+1}} {
      \draw (\x,-.15) rectangle +(0.85,.50);
      \node at (\x+.425,.1) {$\lab$};
    }
    \draw[very thick,mplblue] (5,-.15) rectangle +(0.85,.50);
    \draw[very thick,mplblue] (1,.65) -- (1,.8) -- (5.85,.8) -- (5.85,.65);
    \node[mplblue,above] at (3.425,.8) {$R$ recent code blocks, $\R = \set{a,\ldots,m}$};
    \draw[very thick,mplred] (0,-.3) -- (0,-.45) -- (5.85,-.45) -- (5.85,-.3);
    \draw[very thick,mplred] (1,-.55) -- (1,-.7) -- (6.85,-.7) -- (6.85,-.55);
    \node[mplred,below right] at (0,-.75) {uniqueness windows of size $W$: at most $t$ errors each};
    \draw (0,-1.7) -- (0,-1.85) -- (6.85,-1.85) -- (6.85,-1.7);
    \node[below] at (3.425,-1.85) {decoding region: $R+2$ code blocks};
  \end{tikzpicture}
  \caption{%
    Schematic of the geometry for decoding a measurement round $m\ge R$, in a case with uniqueness windows of size $W=R+1$.
    A decoder reads the syndromes $\sigma_a,\ldots,\sigma_m$ of the $R$ code blocks in $\R=\set{a,\ldots,m}$ (blue), and predicts the logical flip at measurement round $m$ (outlined in blue).
    The relevant syndromes and logical flip are affected only by errors that act on the $R+2$ code blocks $a-1,\ldots,m+1$, which form the decoding region of measurement round $m$.
  }
  \label{fig:window}
\end{figure}
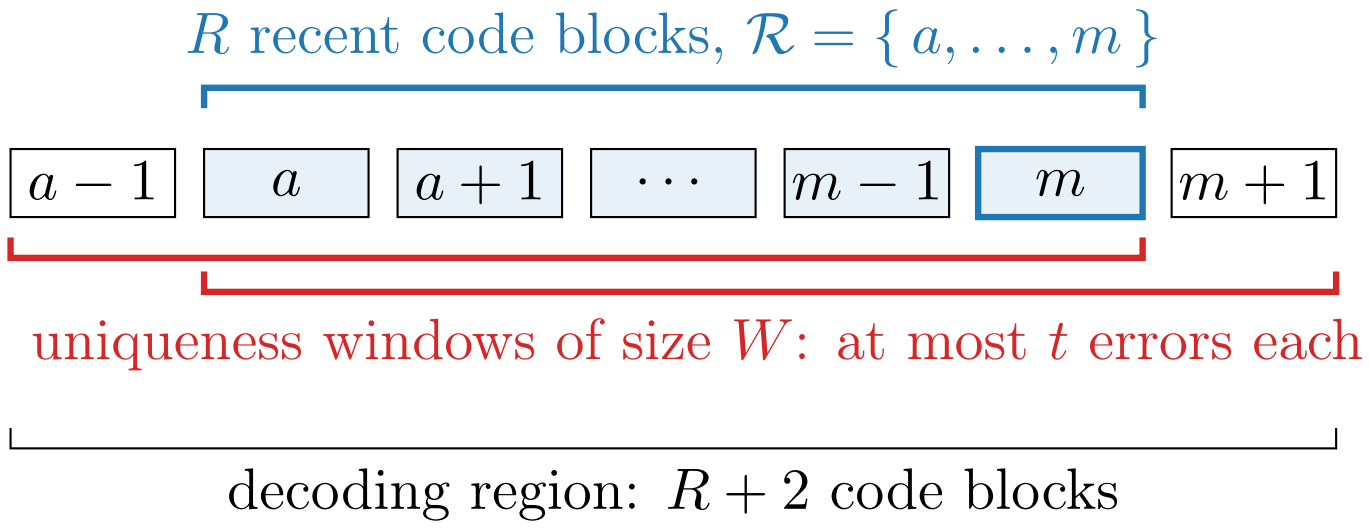

In the code-capacity setting, a fault is a vector $e\in\F_2^n$, and an error is a fault of Hamming weight one.
A code-capacity decoder maps a syndrome $\sigma\in\F_2^r$ to the logical flip $L\cdot e$ induced by a fault $e$ responsible for that syndrome, with $He=\sigma$.
Many faults can reproduce the same syndrome, and they can cause different logical flips, because two faults can differ by a logical operator such as $L$.
The standard way to resolve this ambiguity is to assume that the fault has few errors.
Every vector $y\in\F_2^n$ with $Hy=0$ and $L\cdot y=1$ is the support of a nontrivial logical operator, which has weight at least $d$, so
\begin{align}
  \label{eq:distance}
  L\cdot y = 0 \quad \text{for every} \quad y\in\F_2^n \quad \text{with} \quad Hy=0 \quad \text{and} \quad \abs{y} < d.
\end{align}
As a corollary, two faults $e$ and $e'$ with the same syndrome and at most $t$ errors each differ by $y=e+e'$ with $Hy=0$ and $\abs{y} \le 2t < d$, so by \cref{eq:distance} they induce the same logical flip:
\begin{align}
  \label{eq:cc-uniqueness}
  L\cdot e = L\cdot e' \quad \text{for every} \quad e,e'\in\F_2^n \quad \text{with} \quad He=He' \quad \text{and} \quad \abs{e},\abs{e'} \le t.
\end{align}
For the $T$ sequence, an analogue of \cref{eq:cc-uniqueness} holds for faults that are sparse, with only a few errors in every fixed-size window of consecutive code blocks.
To state the analogue precisely, we first define the decoding geometry of a measurement round, and then sparse faults.
\begin{definition}[Decoding geometry]\label{def:geometry}
  Let $R\ge1$ be an integer, $m$ a measurement round, and $a=\max\set{m-R+1,0}$.
  \begin{itemize}
    \item The \emph{recent code blocks} at measurement round $m$ are those in $\R=\set{a,\ldots,m}$.
    \item The \emph{decoding region} of measurement round $m$ is $\set{\max\set{a-1,0},\ldots,m+1}$, or the recent code blocks together with code block $m+1$ and, if $a\ge1$, code block $a-1$.
    \item A \emph{uniqueness window} of measurement round $m$ is a set of $W$ consecutive code blocks in the decoding region, or the whole decoding region if it is shorter, with $W=O(\log t)$ given below in \cref{eq:geometry}.
  \end{itemize}
\end{definition}
\cref{fig:window} sketches the decoding geometry for one measurement round.

\begin{definition}[Recent syndromes and sparse explanations]\label{def:sparse}
  Let $R$, $m$, and $a$ be as in \cref{def:geometry}, and let $b\ge0$ be an integer.
  \begin{itemize}
    \item The \emph{recent syndromes} at measurement round $m$ are the syndromes $\sigma_a,\ldots,\sigma_m$ of the recent code blocks.
    \item An \emph{explanation} of recent syndromes is a fault $F$ that reproduces these syndromes, that is, $H\zeta_k(F)=\sigma_k$ for every $k\in\R$.
    \item A uniqueness window \emph{contains} an error if the error acts on a code block in the window.
    \item A fault is \emph{$b$-sparse} at measurement round $m$ if every uniqueness window of round $m$ contains at most $b$ errors of the fault.
  \end{itemize}
\end{definition}

\subsection{Flip uniqueness}
\label{sec:theorem}

If $R$ is large enough, the $T$ sequence has a property that we call \emph{flip uniqueness}: all $t$-sparse explanations of the recent syndromes have the same effect on the logical observable.
The following theorem states flip uniqueness precisely; its full proof is in \cref{app:proof}.
\begin{theorem}[Flip uniqueness]\label{thm:flip}
  Consider the $T$ sequence of \cref{sec:model} with a self-dual $\params{n,1,d}$ code, let $\mathrm{Fib}_1=\mathrm{Fib}_2=1$ and $\mathrm{Fib}_{j+1}=\mathrm{Fib}_j+\mathrm{Fib}_{j-1}$ be the Fibonacci numbers, and for $t=\lfloor\frac{d-1}{2}\rfloor\ge1$ let
  \begin{align}
    \label{eq:geometry}
    W(t) = \min\set{j:\mathrm{Fib}_j\ge 2t+1},
    &&
    R_*(t) =
    \begin{cases}
      W-2, & \mathrm{Fib}_W\ge2t+2, \\ W-1, & \mathrm{Fib}_W=2t+1.
    \end{cases}
  \end{align}
  Let $R\ge R_*(t)$, let $m$ be any measurement round, and let there be no $S^\dag$ gates on code blocks $k\le R_*-2$.
  If two faults $F$ and $F'$ are $t$-sparse at measurement round $m$ and yield the same recent syndromes $\sigma_a,\ldots,\sigma_m$, then their logical flips at measurement round $m$ are equal, $L\cdot\zeta_m(F)=L\cdot\zeta_m(F')$ (see \cref{def:fault,def:image,def:sparse}).
\end{theorem}
\begin{proof}[Proof sketch]
  Write $\zeta_j=\zeta_j(F)$ and $\zeta'_j=\zeta_j(F')$, so that $H\zeta_j=H\zeta'_j$ for $j\in \R$, and let $y=\zeta_m+\zeta'_m$.
  The logical flips of the two faults differ by $L\cdot y$, and $Hy=0$ by construction.
  It suffices to show that $L\cdot y=0$, for which we consider two cases.
  \begin{enumerate}[label=(\roman*)]
    \item\label{case:Sm_0} \textbf{\boldmath$s_m=0$}.
      Only errors on the code blocks $m-1$, $m$, and $m+1$ contribute to $\zeta_m$, and each of these errors contributes Hamming weight at most one to $\zeta_m$.
      These code blocks lie in one uniqueness window, so $\abs{y}\le2t$, and hence $L\cdot y=0$ by \cref{eq:distance}.
    \item\label{case:Sm_1} \textbf{\boldmath$s_m=1$}.
      By \cref{eq:zeta}, $\zeta_m$ now contains the term $x_m$, so a two-qubit $X\otimes Z$ error on code block $m$ contributes Hamming weight two to $\zeta_m$, and $\abs{y}$ can exceed $2t$.
      However, the Pauli $X$ part of this error, $x_m$, also enters $\zeta_{m-1}$, so this contribution cancels in the sum $\zeta_{m-1} + \zeta_m$.
      The proof in \cref{app:proof} exploits such cancellations by summing over consecutive measurement rounds.
      For a set $J\subseteq\R$ of consecutive code blocks, the vector $y_J=\sum_{j\in J}(\zeta_j+\zeta'_j)$ has $Hy_J=0$, and if $\abs{y_J}\le2t$, then $L\cdot y_J=0$ by \cref{eq:distance}.
      It therefore suffices to write $y$ as a sum of vectors $y_J$ with $\abs{y_J}\le2t$.
      The proof in \cref{app:proof} shows that this is always possible when every uniqueness window of measurement round $m$ contains at most $2t$ errors of the two faults, using an induction over the oldest code blocks that leads to \cref{eq:geometry}.
      \qedhere
  \end{enumerate}
\end{proof}
\cref{eq:geometry} gives $(W,R_*)=(4,3),(5,4),(6,4)$ for $t=1,2,3$, and generally $(W,R_*)$ are $O(\log t)$.

In analogy to the code-capacity setting, \cref{thm:flip} implies that a decoder need only return the logical flip induced by \emph{any} $t$-sparse explanation of the recent syndromes in order to be correct when the actual fault is $t$-sparse.
Such a decoder fails only if some uniqueness window contains more than $t$ errors, which happens with probability $O(p^{t+1})$ when each error of the noise model of \cref{sec:model} occurs independently with probability $O(p)$.

\subsection{Warm-up injections}
\label{sec:warmup}

The requirement of \cref{thm:flip} that code blocks $k\le R_*-2$ receive no feedforward $S^\dag$ gate concerns the first measurement rounds, which have too short a syndrome history to identify the Pauli $X$ errors that such a gate turns into Pauli $Z$ errors.
This requirement can be met by beginning the injection sequence with $R_*-2$ \emph{warm-up injections}, in which code blocks $1,\ldots,R_*-2$ are prepared in $\ket{+}$ or $\ket{+i}$ instead of $\ket{T}$ and receive no feedforward $S^\dag$ gate.
Up to a logical Pauli operator that can be tracked in software, each warm-up injection is equivalent to a Steane error-correction cycle for $Z$ errors followed by the logical gate $H$ or $SH$, so the warm-up injections can implement part of the Clifford gate $C_\mathrm{I}$ that precedes all $T$ gates.
We assume these warm-up injections throughout this work.

\section{The Bootstrap decoder}
\label{sec:decoder}

In this section, we describe the Bootstrap decoder, which reads the recent syndromes and, if a sufficiently sparse fault reproduces these syndromes, returns the logical flip induced by this fault.
If Bootstrap finds that no such fault exists, it returns a provisional flip and raises an erasure flag, so that the measurement round can be passed to a slower fallback decoder.

At a high level, Bootstrap works as follows.
To determine the logical flip $L\cdot\zeta_m$ at the latest measurement round $m$, Bootstrap queries its inner decoder, a minimum-weight code-capacity decoder for a single code block, at sums $\sigma_K=\sum_{k\in K}\sigma_k$ of the recent syndromes (see \cref{def:image,def:sparse}).
If a fault reproduces the recent syndromes, each sum $\sigma_K$ is the syndrome of the synthetic error $\zeta_K=\sum_{k\in K}\zeta_k$ of this fault, and if this synthetic error has low weight, the inner decoder returns its logical flip $L\cdot\zeta_K$.
For a sparse fault, $L\cdot\zeta_m$ can then be recovered as a sum of the logical flips of low-weight synthetic errors.
Which synthetic errors have low weight depends on the locations of two-qubit $X\otimes Z$ errors, which Bootstrap does not know, so Bootstrap considers every sparse placement of these errors.
For each placement, Bootstrap uses the outputs of the inner decoder to rule out the placement or, when possible, to compute a candidate value of $L\cdot\zeta_m$.
If all candidate values are equal, Bootstrap returns that value; otherwise, Bootstrap raises an erasure flag.
Before considering any placement, however, Bootstrap runs a quick test that can rule out all sparse faults; if the test does so, Bootstrap exits early with an erasure flag.

We make the above procedure precise in the following subsections, covering the queries to the inner decoder in \cref{sec:queries}, the placements of $X\otimes Z$ errors and candidate values of $L\cdot\zeta_m$ in \cref{sec:hypotheses}, the quick test for sparse faults in \cref{sec:screen}, the full Bootstrap algorithm in \cref{sec:algorithm}, and the guarantees of Bootstrap in \cref{sec:guarantees}.
We close the section by describing a search variant of Bootstrap in \cref{sec:search} and discussing fallback decoders in \cref{sec:fallback}.

\subsection{Queries to the inner decoder}
\label{sec:queries}

Let $(D,w)$ be a minimum-weight code-capacity \emph{inner decoder} for a single code block: given a syndrome $\sigma\in\F_2^r$, it returns the logical flip $D(\sigma)=L\cdot e_\sigma$ of an error vector $e_\sigma\in\F_2^n$ of minimum weight with $He_\sigma=\sigma$, and the weight $w(\sigma)=\abs{e_\sigma}$ of this error vector.
Given the syndrome of an error vector of weight at most $t$, the inner decoder returns its logical flip:
\begin{align}
  \label{eq:inner}
  D(He) = L\cdot e \quad \text{for every} \quad  e\in\F_2^n \quad \text{with} \quad \abs{e}\le t.
\end{align}
We consider queries of the inner decoder at linear combinations of the recent syndromes.
\begin{definition}[Query sets and synthetic errors]\label{def:query}
  A \emph{query set} is a nonempty subset $K\subseteq\R$ of the recent code blocks at measurement round $m$ (see \cref{def:geometry}).
  We write $\sigma_K=\sum_{k\in K}\sigma_k$ for the sum of the syndromes indexed by the query set $K$.
  The \emph{synthetic error} of the query set $K$ for a fault $F$ is $\zeta_K(F)=\sum_{k\in K}\zeta_k(F)$, and if $F$ reproduces the recent syndromes, then its syndrome is $\sigma_K$ (see \cref{def:fault,def:image,def:sparse}).
  We write $\zeta_K$ for $\zeta_K(F)$ when the fault $F$ is clear from context.
\end{definition}

We say that the flip $D(\sigma_K)$ is \emph{correct} for a fault $F$ if $D(\sigma_K)=L\cdot\zeta_K(F)$.
\begin{lemma}[Correct flips]\label{lem:combine}
  Let $F$ be a fault that reproduces the recent syndromes at measurement round $m$, and let $K$ be a query set.
  If $\abs{\zeta_K(F)}\le2t-w(\sigma_K)$, then the flip $D(\sigma_K)$ is correct for $F$.
\end{lemma}
\begin{proof}
  The synthetic error $\zeta_K$ and the error vector $e_{\sigma_K}$ both have syndrome $\sigma_K$, so $H(\zeta_K+e_{\sigma_K})=0$.
  If $\abs{\zeta_K}\le2t-w(\sigma_K)$, then
  \begin{align}
    \abs{\zeta_K+e_{\sigma_K}} \le \abs{\zeta_K} + \abs{e_{\sigma_K}} = \abs{\zeta_K} + w(\sigma_K) \le 2t < d,
  \end{align}
  which by \cref{eq:distance} implies that
  \begin{align}
    0 = L\cdot(\zeta_K+e_{\sigma_K}) = L\cdot \zeta_K + L\cdot e_{\sigma_K} = L\cdot \zeta_K + D(\sigma_K),
  \end{align}
  so $D(\sigma_K) = L\cdot \zeta_K$.
\end{proof}

Bounds on $\abs{\zeta_K}$ can be obtained by counting errors: every error contributes weight at most one to a synthetic error $\zeta_K$, except an $X\otimes Z$ error, which can contribute weight two.
If code block $m$ receives no feedforward $S^\dag$ gate ($s_m=0$), then $\abs{\zeta_m}\le t$ for every $t$-sparse explanation of the recent syndromes, so $D(\sigma_m)=L\cdot\zeta_m$.
If $s_m=1$, however, an $X\otimes Z$ error on code block $m$ contributes weight two to $\zeta_m$, so $t$ errors can result in $\abs{\zeta_m}>t$, and $D(\sigma_m)$ can be wrong.
This error contributes only its Pauli $X$ part to $\zeta_{\set{m-1}}=\zeta_{m-1}$ and only its Pauli $Z$ part to $\zeta_{\set{m-1,m}}=\zeta_{m-1}+\zeta_m$, which sum to $\zeta_m$.
An $X\otimes Z$ error on code block $m-1$, however, contributes weight two to $\zeta_{\set{m-1}}$ or to $\zeta_{\set{m-1,m}}$, depending on $s_{m-1}$.
In general, if $s_m=1$, then for every choice of query sets whose synthetic errors sum to $\zeta_m$, an $X\otimes Z$ error on a suitable code block contributes weight two to the synthetic error of one of these query sets (see \cref{app:direct}).
However, for each fixed placement of $X\otimes Z$ errors, there is a choice of query sets $K$ whose synthetic errors sum to $\zeta_m$ and whose flips $D(\sigma_K)$ are correct for every $t$-sparse explanation with this placement.

\subsection{Hypotheses and candidate flips}
\label{sec:hypotheses}

The weights of the synthetic errors depend on the locations of $X\otimes Z$ errors, which are generally unknown, so we consider \emph{hypotheses}: placements of these errors on the code blocks in $\R$.
For each hypothesis, we bound the weights of the synthetic errors $\zeta_K$ and identify query sets whose flips $D(\sigma_K)$ are correct for any $t$-sparse explanation of recent syndromes that is described by the hypothesis.
\begin{definition}[Hypotheses]\label{def:hypothesis}
  A \emph{hypothesis} $\theta$ is a placement of $X\otimes Z$ errors, specified by an integer $\theta_k\ge0$ for each code block $k\in\R$, with $\theta_k=0$ elsewhere (see \cref{def:fault,def:geometry}).
  We say that $\theta$ \emph{describes} a fault that has $\theta_k$ $X\otimes Z$ errors on code block $k$ for each $k\in\R$.
\end{definition}
To bound the weight of a synthetic error $\zeta_K$ under a hypothesis $\theta$, we define the following coefficients of the query set $K$,
\begin{align}
  \label{eq:coeffs}
  \alpha_k = [k\in K],
  &&
  \beta_k = s_k\alpha_k \oplus \alpha_{k-1} \oplus \alpha_{k+1},
  &&
  \gamma_k = \alpha_k + \beta_k,
\end{align}
where $s_k$ indicates whether code block $k$ receives a feedforward $S^\dag$ gate, $[k\in K]$ is $1$ if $k\in K$ and $0$ otherwise, $\oplus$ denotes addition modulo 2, and $+$ denotes integer addition.
By \cref{eq:zeta}, $\zeta_K=\sum_k(\alpha_kz_k+\beta_kx_k)$.
An $X\otimes Z$ error on code block $k$ therefore contributes weight $\gamma_k\in\set{0,1,2}$ to $\zeta_K$, since its Pauli $Z$ part enters $z_k$ and its Pauli $X$ part enters $x_k$.
\begin{lemma}[Weight bounds]\label{lem:bounds}
  Let $F$ be a $t$-sparse fault that reproduces the recent syndromes $\sigma_a,\ldots,\sigma_m$, let $\theta$ be the hypothesis that describes $F$, and let $K$ be a query set.
  The synthetic error $\zeta_K=\zeta_K(F)$ and the weight $w(\sigma_K)$ satisfy:
  \begin{enumerate}[label=(\roman*)]
    \item\label{ub:upper} $w(\sigma_K)\le\abs{\zeta_K}\le\mathrm{ub}_K^\theta$, where
      \begin{align}
        \label{eq:ub}
        \mathrm{ub}_K^\theta = \sum_k\theta_k\gamma_k + \min_C\sum_{Q\in C}\left(t-\theta_Q\right),
      \end{align}
      with $\theta_Q=\sum_{k\in Q}\theta_k$, and the minimum runs over the sets $C$ of uniqueness windows that cover all code blocks $k$ with $\gamma_k\ge1$; and
    \item\label{ub:lower} $w(\sigma_K)\ge\mathrm{lb}_K^\theta$, where
      \begin{align}
        \label{eq:lb}
        \mathrm{lb}_K^\theta = \min\set{2\hat\gamma_K^\theta,\tilde{d}}-\mathrm{ub}_K^\theta,
      \end{align}
      with $\hat\gamma_K^\theta=\max\set{\gamma_k:\theta_k=1}$, or $\hat\gamma_K^\theta=0$ if no code block has $\theta_k=1$, and with $\tilde{d}\le d$ the minimum weight of a nonzero vector with zero syndrome.
  \end{enumerate}
\end{lemma}
\begin{proof}
  For part~\ref{ub:upper}, $w(\sigma_K)\le\abs{\zeta_K}$ because $w(\sigma_K)$ is the minimum weight of the vectors with syndrome $\sigma_K$, and $\zeta_K$ is such a vector.
  The first sum in \cref{eq:ub} bounds the weight that the $X\otimes Z$ errors placed by $\theta$ contribute to $\zeta_K$.
  Every other error of $F$ contributes weight at most one to $\zeta_K$, and since $F$ is $t$-sparse, each uniqueness window $Q$ contains at most $t-\theta_Q$ of these errors.
  Since such an error contributes only if it acts on a code block $k$ with $\gamma_k\ge1$, it suffices to add the bounds $t-\theta_Q$ over a set $C$ of uniqueness windows that covers these code blocks.
  Each covering set $C$ thus gives an upper bound $\sum_{Q\in C}(t-\theta_Q)$ on the number of contributing remaining errors, and the minimum over $C$ gives the tightest such bound, so $\abs{\zeta_K}\le\mathrm{ub}_K^\theta$.

  For part~\ref{ub:lower}, if no code block has $\theta_k=1$, then $\hat\gamma_K^\theta=0$, so $\mathrm{lb}_K^\theta\le0$ and the claim is trivial.
  Otherwise, let $k$ be a code block with $\theta_k=1$ and $\gamma_k=\hat\gamma_K^\theta$, and write $\zeta_K=\eta+(\zeta_K-\eta)$, where $\eta$ is the contribution of the $X\otimes Z$ error on code block $k$.
  The weight of this contribution is $\abs{\eta}=\hat\gamma_K^\theta$, while the remainder $\zeta_K-\eta$, which is the sum of the contributions of all other errors, has weight $\abs{\zeta_K-\eta}\le\mathrm{ub}_K^\theta-\hat\gamma_K^\theta$ by the argument for part~\ref{ub:upper}.
  Since $\abs{u+v}\ge\abs{u}-\abs{v}$ for all binary vectors $u$ and $v$, it follows that
  \begin{align}
    \abs{\zeta_K}
    \ge \abs{\eta} - \abs{\zeta_K-\eta}
    \ge \hat\gamma_K^\theta - (\mathrm{ub}_K^\theta-\hat\gamma_K^\theta)
    = 2\hat\gamma_K^\theta - \mathrm{ub}_K^\theta.
  \end{align}
  Let $e_{\sigma_K}$ be a minimum-weight vector with $He_{\sigma_K}=H\zeta_K=\sigma_K$.
  If $e_{\sigma_K}=\zeta_K$, then $w(\sigma_K)=\abs{\zeta_K}\ge2\hat\gamma_K^\theta-\mathrm{ub}_K^\theta$.
  Otherwise, $e_{\sigma_K}-\zeta_K$ is a nonzero vector with zero syndrome, so
  \begin{align}
    \tilde{d}\le\abs{e_{\sigma_K}-\zeta_K}\le w(\sigma_K)+\abs{\zeta_K}\le w(\sigma_K)+\mathrm{ub}_K^\theta.
  \end{align}
  In both cases, $w(\sigma_K)\ge\min\set{2\hat\gamma_K^\theta,\tilde{d}}-\mathrm{ub}_K^\theta$.
  Code blocks with $\theta_k\ge2$ are excluded from $\hat\gamma_K^\theta$ in \cref{eq:lb} because they yield a trivial lower bound: their $X\otimes Z$ errors contribute $\theta_k\gamma_k\ge2\gamma_k$ to $\mathrm{ub}_K^\theta$, so $2\gamma_k-\mathrm{ub}_K^\theta\le0$.
\end{proof}

Although the weight $\abs{\zeta_K}$ is unknown, the upper bound $\mathrm{ub}_K^\theta$ under a hypothesis $\theta$ identifies query sets that can be trusted for any $t$-sparse explanation described by $\theta$:
\begin{definition}[Query sets trusted by a hypothesis]\label{def:trust}
  A query set $K$ is \emph{trusted by} hypothesis $\theta$ if $\mathrm{ub}_K^\theta\le2t-w(\sigma_K)$.
\end{definition}
The flips of query sets trusted by $\theta$ are correct for any $t$-sparse explanation of recent syndromes that is described by $\theta$, so if their synthetic errors sum to $\zeta_m$, their flips sum to the logical flip $L\cdot\zeta_m$:
\begin{lemma}[Flips trusted by a hypothesis]\label{lem:trusted}
  Let $F$ be a $t$-sparse fault that reproduces the recent syndromes $\sigma_a,\ldots,\sigma_m$, let $\theta$ be the hypothesis that describes $F$, and let $\mathcal K$ be a family of query sets that are trusted by $\theta$.
  \begin{enumerate}[label=(\roman*)]
    \item\label{trusted:correct} $D(\sigma_K)=L\cdot\zeta_K(F)$ for every query set $K\in\mathcal K$.
    \item\label{trusted:sum} $\sum_{K\in\mathcal K}D(\sigma_K)=L\cdot\zeta_J(F)$, where $J\subseteq\R$ is the set with indicator vector $\chi_J=\sum_{K\in\mathcal K}\chi_K$ and $\zeta_J(F)=\sum_{k\in J}\zeta_k(F)$.
  \end{enumerate}
\end{lemma}
\begin{proof}
  For part~\ref{trusted:correct}, $\abs{\zeta_K}\le\mathrm{ub}_K^\theta\le2t-w(\sigma_K)$ by part~\ref{ub:upper} of \cref{lem:bounds}, so $D(\sigma_K)$ is correct for $F$ by \cref{lem:combine}.
  Part~\ref{trusted:sum} follows from part~\ref{trusted:correct} by linearity.
\end{proof}

\cref{lem:bounds,lem:trusted} can be used to rule out hypotheses that are inconsistent with any $t$-sparse explanation of the recent syndromes, and to compute candidate flips from the hypotheses that are not ruled out:
\begin{algorithm}[Evaluating a hypothesis]\label{alg:evaluate}
  Given a hypothesis $\theta$ and the outputs $D(\sigma_K)$ and $w(\sigma_K)$ of the inner decoder for every query set $K$:
  \begin{enumerate}[label=\arabic*.,ref=\arabic*]
    \item\label{eval:weights} If $w(\sigma_K)<\mathrm{lb}_K^\theta$ or $w(\sigma_K)>\mathrm{ub}_K^\theta$ for some query set $K$, rule out $\theta$.
    \item\label{eval:flips} Otherwise, collect the row vectors $(\chi_K,D(\sigma_K))\in\F_2^{\R}\times\F_2$ of all query sets $K$ trusted by $\theta$ into a matrix $M$.
      If $(0,1)$ lies in the row space of $M$, rule out $\theta$.
    \item\label{eval:candidate} Otherwise, if $(\chi_{\set{m}},f)$ lies in the row space of $M$ for some bit $f$, return $f$ as the \emph{candidate flip} of $\theta$; if no such bit exists, return no candidate flip.
  \end{enumerate}
  Steps~\ref{eval:flips} and~\ref{eval:candidate} can be carried out together by Gaussian elimination of $M$ over $\F_2$.
\end{algorithm}
A hypothesis $\theta$ \emph{passes} \cref{alg:evaluate} if \cref{alg:evaluate} does not rule out $\theta$.
\begin{lemma}[Correctness of the evaluation]\label{lem:evaluate}
  If $\theta$ describes a $t$-sparse explanation $F$ of the recent syndromes, then $\theta$ passes \cref{alg:evaluate}, and \cref{alg:evaluate} returns either the logical flip $L\cdot\zeta_m(F)$ or no candidate flip.
\end{lemma}
\begin{proof}
  Since $\theta$ describes the $t$-sparse explanation $F$, \cref{lem:bounds} gives $\mathrm{lb}_K^\theta\le w(\sigma_K)\le\mathrm{ub}_K^\theta$ for every query set $K$, so \cref{alg:evaluate} proceeds to step~\ref{eval:flips}.
  Every vector in the row space of $M$ is a sum of rows $(\chi_K,D(\sigma_K))$ for query sets $K$ trusted by $\theta$, so by part~\ref{trusted:sum} of \cref{lem:trusted}, it has the form $(\chi_J,L\cdot\zeta_J)$ for some $J\subseteq\R$.
  In particular, a vector $(0,f)$ in the row space has $J=\set{}$ and $f=0$, so $(0,1)$ is not in the row space of $M$, and \cref{alg:evaluate} proceeds to step~\ref{eval:candidate}.
  Likewise, a vector $(\chi_{\set{m}},f)$ in the row space, if it exists, has $J=\set{m}$ and $f=L\cdot\zeta_m$, so step~\ref{eval:candidate} of \cref{alg:evaluate} returns either $L\cdot\zeta_m$ or no candidate flip.
\end{proof}
\cref{alg:evaluate} is the core of Bootstrap, which evaluates every hypothesis that describes $t$-sparse faults and combines their candidate flips.

\subsection{Screening for sparse explanations}
\label{sec:screen}

Before evaluating hypotheses, Bootstrap checks a necessary condition for the recent syndromes to have a $t$-sparse explanation, and raises an erasure flag if this condition fails.
By \cref{lem:evaluate}, passing \cref{alg:evaluate} is \emph{necessary} for a hypothesis $\theta$ to describe a $t$-sparse explanation of the recent syndromes, but it is not \emph{sufficient}.
In particular, step~\ref{eval:weights} of \cref{alg:evaluate} compares each weight $w(\sigma_K)$ separately with an upper bound $\mathrm{ub}_K^\theta$ on $\abs{\zeta_K}$ that holds for every $t$-sparse fault described by $\theta$.
A $t$-sparse explanation, however, must satisfy $w(\sigma_K)\le\abs{\zeta_K}$ for all query sets $K$ at once.
So if no single $t$-sparse fault satisfies these inequalities for all query sets, the recent syndromes have no $t$-sparse explanation.

In principle, the existence of a suitable $t$-sparse fault could be decided by a brute-force search over $n^{O(t)}$ faults (see the later \cref{sec:search}).
We instead consider a weaker condition, in which each weight $\abs{\zeta_K}$ of a fault is replaced by an upper bound that depends only on the fault's configuration:
\begin{definition}[Fault configurations]\label{def:config}
  A \emph{fault configuration}, or \emph{configuration}, of measurement round $m$ is a pair $(\ell,q)$ of vectors of nonnegative integers that count errors in the decoding region (see \cref{def:fault,def:geometry}):
  \begin{enumerate}[label=(\roman*)]
    \item\label{config:single} $\ell_k$ counts single-block errors on code block $k$ of the decoding region, and
    \item\label{config:coupling} $q_{k,\tau}$ counts coupling errors on code blocks $(k-1,k)$ that both lie in the decoding region, for bits $\tau=(\tau_1,\tau_2,\tau_3)\in\F_2^3$ that are not all zero.
  \end{enumerate}
  The bits $\tau_1$, $\tau_2$, and $\tau_3$ indicate whether a coupling error on code blocks $(k-1,k)$ adds a nonzero vector to the effective supports $z_{k-1}$, $z_k$, and $x_k$, respectively (see \cref{def:signatures}).
  A configuration is \emph{$t$-sparse} if $\sum_{k\in Q}\ell_k+\sum_{(k,\tau):\,k-1\in Q\text{ or }k\in Q}q_{k,\tau}\le t$ for every uniqueness window $Q$.
\end{definition}
A fault $F$ determines a configuration $(\ell,q)$ that counts the errors of $F$ according to \cref{def:config}, with one exception: a coupling error on code blocks $(a-2,a-1)$ counts as a single-block error on code block $a-1$.
This exception allows \cref{def:config} to omit coupling errors on code blocks $(a-2,a-1)$, which reduces the number of $t$-sparse configurations to enumerate.
If a fault is $t$-sparse, then its configuration is as well.

To bound each weight $\abs{\zeta_K}$ of a fault by a number that depends only on the fault's configuration, we bound the weight that each error contributes to $\zeta_K=\sum_k(\alpha_k z_k+\beta_k x_k)$, where $K$ is a query set and the coefficients $\alpha_k$ and $\beta_k$ are defined in \cref{eq:coeffs}.
The errors counted by a configuration contribute as follows:
\begin{enumerate}[label=(\roman*)]
  \item A single-block error on code block $k$ adds a vector of weight at most one to each of the effective supports $z_k$ and $x_k$, so it contributes weight at most $\gamma_k=\alpha_k+\beta_k$ to $\zeta_K$.
  \item A coupling error on code blocks $(k-1,k)$ adds the same unit vector to each of the effective supports indicated by $\tau_1$, $\tau_2$, and $\tau_3$.
    In terms of $\omega_k=(\alpha_{k-1},\alpha_k,\beta_k)\in\F_2^3$, this coupling error therefore contributes weight $\omega_k\cdot\tau$ (taken modulo 2) to $\zeta_K$.
\end{enumerate}
Summing these contributions over the errors counted by a configuration $(\ell,q)$ gives the entries of its bound vector:
\begin{definition}[Bound vectors]\label{def:bound}
  The \emph{bound vector} $g(\ell,q)$ of a configuration $(\ell,q)$ has, for each query set $K$, the entry
  \begin{align}
    g_K(\ell,q) = \sum_k\gamma_k\ell_k + \sum_{(k,\tau)}(\omega_k\cdot\tau)\,q_{k,\tau},
  \end{align}
  with the coefficients $\gamma_k$ of $K$ in \cref{eq:coeffs} and $\omega_k=(\alpha_{k-1},\alpha_k,\beta_k)$.
  A bound vector $g'$ \emph{dominates} a bound vector $g$ if $g'_K\ge g_K$ for every query set $K$.
  A bound vector of a $t$-sparse configuration is \emph{maximal} if it is not dominated by any other bound vector of a $t$-sparse configuration.
\end{definition}
So if $(\ell,q)$ is the configuration of a fault $F$, then $\abs{\zeta_K(F)}\le g_K(\ell,q)$ for every query set $K$.
If $F$ also reproduces the recent syndromes, then $w(\sigma_K)\le\abs{\zeta_K(F)}$, so comparing the weights $w(\sigma_K)$ with the maximal bound vectors gives a necessary condition for the existence of a $t$-sparse explanation:
\begin{lemma}[Screening]\label{lem:screen}
  If the recent syndromes $\sigma_a,\ldots,\sigma_m$ have a $t$-sparse explanation, then there exists a maximal bound vector $g$ with $w(\sigma_K)\le g_K$ for every query set $K$.
\end{lemma}
\begin{proof}
  The configuration $(\ell,q)$ of a $t$-sparse explanation $F$ is $t$-sparse, and $w(\sigma_K)\le\abs{\zeta_K(F)}\le g_K(\ell,q)$ for every query set $K$.
  Since there are finitely many $t$-sparse configurations, $g(\ell,q)$ is dominated by a maximal bound vector $g$, so $w(\sigma_K)\le g_K$ for every query set $K$.
\end{proof}
\cref{lem:screen} can be used to rule out the existence of a $t$-sparse explanation of the recent syndromes $\sigma_a,\ldots,\sigma_m$ using maximal bound vectors.
Maximal bound vectors depend only on $t$, on the $S^\dag$-gate placement bits $s_a,\ldots,s_m$, and on the size of the decoding region, but not on the recent syndromes.
Maximal bound vectors can therefore be identified offline, in advance of a quantum computation, by enumerating the bound vectors of all $t$-sparse configurations and keeping the maximal ones.
Applying \cref{lem:screen} at a measurement round then requires only comparing the weights $w(\sigma_K)$ with each stored maximal bound vector.

\subsection{The Bootstrap algorithm and its costs}
\label{sec:algorithm}

Here we provide the Bootstrap algorithm and briefly discuss its computational cost.
In short, Bootstrap combines the screening for sparse explanations of \cref{sec:screen} with the evaluation of hypotheses by \cref{alg:evaluate} to identify the logical flip induced by sparse explanations of recent syndromes.
\begin{algorithm}[Bootstrap]\label{alg:bootstrap}
  Let $R=R_*(t)$ (see \cref{eq:geometry}).

  \emph{Offline.} For every size of the decoding region and every choice of $S^\dag$-gate placement bits for recent code blocks, compute the following:
  \begin{itemize}
    \item The maximal bound vectors of $t$-sparse fault configurations (see \cref{def:bound}).
    \item The bounds $\mathrm{ub}_K^\theta$ and $\mathrm{lb}_K^\theta$ of \cref{eq:ub,eq:lb} for every query set $K$ and every hypothesis $\theta$ that describes $t$-sparse faults.
  \end{itemize}

  \emph{Online.} At measurement round $m$, given the recent syndromes $\sigma_a,\ldots,\sigma_m$ and the $S^\dag$-gate placement bits $s_a,\ldots,s_m$ of the recent code blocks $\R=\set{a,\ldots,m}$ (see \cref{def:geometry,def:sparse}):
  \begin{enumerate}[label=\arabic*.,ref=\arabic*]
    \item\label{boot:query} For every query set $K\subseteq\R$, query the inner decoder at $\sigma_K=\sum_{k\in K}\sigma_k$ to obtain $D(\sigma_K)$ and $w(\sigma_K)$.
    \item\label{boot:screen} If no maximal bound vector $g$ satisfies $w(\sigma_K)\le g_K$ for every query set $K$, return the provisional flip $D(\sigma_m)$ and raise an erasure flag.
    \item\label{boot:evaluate} Otherwise, apply \cref{alg:evaluate} to every hypothesis $\theta$ that describes $t$-sparse faults, that is, with $\theta_Q=\sum_{k\in Q}\theta_k\le t$ for every uniqueness window $Q$, and collect the candidate flips into a set $\Phi$.
    \item\label{boot:return} If $\Phi=\set{f}$ for a single bit $f$, return $f$; otherwise, return the provisional flip $D(\sigma_m)$ and raise an erasure flag.
  \end{enumerate}
\end{algorithm}

\begin{table}[p]
  \centering
  \caption{%
    Runtime and memory costs of \cref{alg:bootstrap}.
    Every table entry depends on the choice of self-dual $\params{n,1,d}$ code only through $t=\lfloor\frac{d-1}{2}\rfloor$.
    Here $\varphi=(1+\sqrt5)/2$ is the golden ratio and $\log_\varphi2\approx1.4404$.
    Memory is counted in bits, and each integer in $\set{0,1,\ldots,i_\mathrm{max}}$ is stored in $\lceil\log_2(i_\mathrm{max}+1)\rceil$ bits.
    Numbers in parentheses are the memory footprint of the same data in compressed form, storing repeated vectors only once\protect\footnotemark[1].
    ``Offline'' table entries are totals over all sizes of the decoding region and all choices of the $S^\dag$-gate placement bits $s_a,\ldots,s_m$ that can occur.
    ``Online'' table entries are for a measurement round with $\abs{\R}=R_*$ recent code blocks, and are maximized over choices of the bits $s_a,\ldots,s_m$.
    Apart from the queries to the inner decoder, online runtime is counted in \emph{primitive operations}, namely bitwise XORs and comparisons of integers with at most $n$ bits.
    All asymptotic bounds follow from $R_*=O(\log t)$: there are $2^{R_*}-1$ query sets, $\binom{R_*+t}{t}$ hypotheses, and $t^{O(R_*)}$ fault configurations, since a $t$-sparse configuration consists of $O(R_*)$ integers from $0$ to $t$ (see \cref{def:config}).
    Memory and runtime are polynomial in these counts.
    Precise numbers for $t=1,3,5$ were computed by exhaustive enumeration.
  }
  \label{tab:costs}
  \vspace{1em}
  \begin{tabular}{lcccc}
    \toprule
    & general & $t=1$ & $t=3$ & $t=5$
    \\ \midrule\midrule
    \multicolumn{5}{l}{\emph{Offline, once}}
    \\ \midrule\midrule
    $t$-sparse fault configurations & $t^{O(\log t)}$ & $360$ & $230{,}820$ & $104{,}614{,}612$
    \\ \midrule
    total bits of pre-computed memory & $t^{O(\log t)}$ & \twolines{$1{,}704$}{($702$)} & \twolines{$76{,}692$}{($26{,}950$)} & \twolines{$3{,}536{,}802$}{($950{,}145$)}
    \\ \midrule\midrule
    \multicolumn{5}{l}{\emph{Online, at each measurement round}}
    \\ \midrule\midrule
    recent code blocks, $R_*$ & \cref{eq:geometry}, $O(\log t)$ & $3$ & $4$ & $5$
    \\ \midrule
    queries to the inner decoder (step~\ref{boot:query}) & $2^{R_*}-1=O(t^{\log_\varphi2})$ & $7$ & $15$ & $31$
    \\ \midrule
    maximal bound vectors (step~\ref{boot:screen}) & $t^{O(\log t)}$ & $4$ & $35$ & $462$
    \\ \midrule
    number of hypotheses (step~\ref{boot:evaluate}) & $\binom{R_*+t}{t}=t^{O(\log t)}$ & $4$ & $35$ & $252$
    \\ \midrule
    number of primitive operations & $t^{O(\log t)}$ & $200$ & $4{,}211$ & $76{,}844$
    \\ \bottomrule
  \end{tabular}
  \footnotetext[1]{Every distinct maximal bound vector is kept once in a shared list, and the weight bounds $(\mathrm{ub}_K^\theta,\mathrm{lb}_K^\theta)_K$ of hypotheses with the same vectors $(\mathrm{ub}_K^\theta)_K$ and $(\hat\gamma_K^\theta)_K$ are kept once in a second list; for each size of the decoding region and choice of the $S^\dag$-gate placement bits $s_a,\ldots,s_m$, only the positions of the corresponding entries in these two lists are stored.}
\end{table}

\cref{tab:costs} summarizes the runtime and memory costs of \cref{alg:bootstrap}.
Some comments:
\begin{itemize}
  \item \emph{Measurement rounds with no $S^\dag$ gate.} If code block $m$ receives no feedforward $S^\dag$ gate ($s_m=0$), every hypothesis that passes \cref{alg:evaluate} yields the candidate flip $D(\sigma_m)$.
    Bootstrap therefore returns $D(\sigma_m)$, whether or not it raises an erasure flag, and step~\ref{boot:evaluate} of \cref{alg:bootstrap} can stop at the first hypothesis that passes \cref{alg:evaluate}.
  \item \emph{Warm-up rounds.} Since code blocks $k\le R_*-2$ receive no feedforward $S^\dag$ gate (see \cref{sec:warmup}), the offline step of \cref{alg:bootstrap} need only consider $s_k=0$ for $k\le R_*-2$.
  \item \emph{Speedup.} \cref{app:short} provides a speedup to step~\ref{boot:evaluate} of \cref{alg:bootstrap} at measurement rounds with $s_m=1$, which can reduce the number of hypotheses that require full evaluation by \cref{alg:evaluate}.
  \item \emph{Bootstrap$^+$.} \cref{app:plus} describes an extension of Bootstrap that tries to decode $(t+1)$-sparse faults when Bootstrap raises an erasure flag.
\end{itemize}

\subsection{Guarantees and blind spots}
\label{sec:guarantees}

Bootstrap comes with a few guarantees, which can be used to bound its failure rate.
\begin{theorem}[Guarantees of Bootstrap]
  \label{thm:direct}
  Consider the $T$ sequence of \cref{sec:model} with a self-dual $\params{n,1,d}$ code and with no $S^\dag$ gates on code blocks $k\le R_*-2$ (as in \cref{thm:flip}).
  The following hold for Bootstrap at every measurement round $m$ (see \cref{alg:bootstrap}):
  \begin{enumerate}[label=(\roman*)]
    \item\label{direct:explained} If the recent syndromes have a $t$-sparse explanation, Bootstrap returns the common logical flip of these explanations and raises no erasure flag (see \cref{def:sparse}).
      In particular, Bootstrap raises an erasure flag only if the recent syndromes have no $t$-sparse explanation.
    \item\label{direct:actual} If the actual fault is $t$-sparse at measurement round $m$, Bootstrap returns its logical flip.
  \end{enumerate}
\end{theorem}
\begin{proof}[Proof (deferred)]
  Part~\ref{direct:explained} of \cref{thm:direct} is proved in \cref{app:direct} (see \cref{thm:single,cor:single}), and part~\ref{direct:actual} follows directly from part~\ref{direct:explained}.
\end{proof}

However, Bootstrap can have blind spots:
\begin{definition}[Blind spots]\label{def:blind}
  A measurement round is a \emph{blind spot} of a decoder if the round's recent syndromes have no $t$-sparse explanation but the decoder returns a flip without an erasure flag.
\end{definition}
Since the actual fault on a blind spot is not $t$-sparse, blind spots occur with probability $O(p^{t+1})$.
Bootstrap can have blind spots because it uses the recent syndromes only to query the inner decoder.
For some codes, it is possible for two different syndrome inputs $(\sigma_a,\ldots,\sigma_m)$ to yield identical outputs $D(\sigma_K)$ and $w(\sigma_K)$ of the inner decoder at every query set $K$, even though only one of these inputs has a $t$-sparse explanation.
Bootstrap therefore returns the same flip for both inputs without raising an erasure flag.
Bootstrap has such blind spots on the $\params{19,1,5}$ 6.6.6 color code (see the example in \cref{app:direct}), but not on the $\params{7,1,3}$ Steane code or the $\params{17,1,5}$ 4.8.8 color code, which can be verified exhaustively.

\subsection{The search variant}
\label{sec:search}

Here we describe a search variant of Bootstrap, called Bootstrap$^\mathrm{search}$, which was used in the experiments of Ref.~\cite{omanakuttan2026magic}.
Motivated by flip uniqueness, Bootstrap$^\mathrm{search}$ searches for a $t$-sparse explanation of the recent syndromes and returns a prediction of its logical flip.
To reduce the size of the search space, Bootstrap$^\mathrm{search}$ determines the single-block errors of an explanation only through their signatures $u_k$ and $v_k$ (see \cref{def:signatures}), so it cannot evaluate $L\cdot\zeta_m$ directly.
Instead, Bootstrap$^\mathrm{search}$ predicts the logical flip $L\cdot\zeta_m$ by expanding it into four terms using \cref{eq:zeta} and replacing each term of the form $L\cdot y$ by $D(Hy)$.
\begin{definition}[Predicted flip]\label{def:predicted}
  The \emph{predicted flip} of a fault at measurement round $m$ is
  \begin{align}
    \label{eq:flip}
    \Pi = D(u_m) + s_mD(v_m) + D(v_{m-1}) + D(v_{m+1}),
  \end{align}
  where $u_k=Hz_k$ and $v_k=Hx_k$ are the $Z$ and $X$ signatures of the fault (see \cref{def:signatures}).
\end{definition}
Since $u_m=\sigma_m+s_mv_m+v_{m-1}+v_{m+1}$ by \cref{eq:syndrome}, $\Pi$ depends only on the syndrome $\sigma_m$ and the $X$ signatures $v_{m-1}$, $v_m$, and $v_{m+1}$.
\begin{lemma}[Soundness of the predicted flip]\label{lem:sound}
  If a fault $F$ is $t$-sparse at measurement round $m$, then its predicted flip $\Pi$ is exactly its logical flip $L\cdot\zeta_m(F)$.
\end{lemma}
\begin{proof}
  Only errors that act on code blocks $m-1$, $m$, and $m+1$ contribute to the effective supports $z_m$, $x_{m-1}$, $x_m$, and $x_{m+1}$.
  These code blocks lie in one uniqueness window, so a $t$-sparse fault has at most $t$ such errors, and each error contributes weight at most one to each effective support.
  Hence each of these effective supports has weight at most $t$, and applying \cref{eq:inner} to each term of \cref{eq:flip} gives $\Pi=L\cdot\zeta_m$.
\end{proof}

Combined with flip uniqueness, \cref{lem:sound} implies that the predicted flips of all $t$-sparse explanations of the recent syndromes are equal, which is the basis of \cref{alg:search}.
\begin{algorithm}[Bootstrap$^\mathrm{search}$]\label{alg:search}
  Let $R=R_*(t)$ (see \cref{eq:geometry}).
  At measurement round $m$, given the recent syndromes $\sigma_a,\ldots,\sigma_m$ and the bits $s_a,\ldots,s_m$ of the recent code blocks (see \cref{def:geometry,def:sparse}):
  \begin{enumerate}[label=\arabic*.,ref=\arabic*]
    \item\label{step:search} For $\nu=0,1,\ldots,t$ in turn, search for a $t$-sparse explanation of the recent syndromes with exactly $\nu$ coupling errors (see \cref{def:fault}).
    \item\label{step:return} At the first $t$-sparse explanation found, stop the search and return the predicted flip $\Pi$ of this explanation according to \cref{eq:flip}.
    \item\label{step:handoff} If no $t$-sparse explanation exists for any $\nu$, return the provisional flip $D(\sigma_m)$ and raise an erasure flag.
  \end{enumerate}
\end{algorithm}
Bootstrap$^\mathrm{search}$ raises an erasure flag exactly on the measurement rounds whose recent syndromes have no $t$-sparse explanation, so Bootstrap$^\mathrm{search}$ has no blind spots (see \cref{def:blind}).

Since the predicted flip of an explanation depends only on $\sigma_m$ and three of its $X$ signatures, the search enumerates \emph{equivalence classes} of faults rather than the faults themselves, where each equivalence class is specified by its coupling errors and by the $X$ signatures of the single-block errors on each code block.
The search prunes this enumeration in several ways: it distributes the bound of $t$ errors per uniqueness window among the code blocks before enumerating, solves the syndrome equations for most signatures instead of enumerating them, and omits coupling errors whose effect on syndromes and logical flips can be reproduced by other errors that the search considers (see \cref{app:pruning}).

When $R=R_*(t)$ (see \cref{eq:geometry}), the decoding region has at most two uniqueness windows, so a $t$-sparse fault has at most $2t$ errors in the decoding region.
Each of these errors contributes $O(n)$ choices of signature to an equivalence class.
Bootstrap$^\mathrm{search}$ therefore examines $O(n^{2t})$ equivalence classes and makes $O(n^{2t})$ queries to the inner decoder.
For the Steane code with $t=1$ and the 4.8.8 color code with $t=2$, a more careful count gives at most $137$ and $122{,}407$ equivalence classes, respectively (see \cref{cor:search-counts}).
Bootstrap, by comparison, makes at most $2^{R_*}-1=O(t^{\log_\varphi2})$ queries to the inner decoder, independently of $n$, which is $7$ queries for the Steane code and $15$ for the 4.8.8 color code.
Bootstrap is thereby more scalable than Bootstrap$^\mathrm{search}$, at the cost of possible blind spots, which occur with probability $O(p^{t+1})$.

\subsection{Fallback decoders}
\label{sec:fallback}

By part~\ref{direct:explained} of \cref{thm:direct}, when Bootstrap raises an erasure flag at measurement round $m$, the recent syndromes have no $t$-sparse explanation, so the actual fault is not $t$-sparse.
Measurement round $m$ can then be passed to a slower \emph{fallback decoder}.
Alternatively, a controller can act on the erasure flag without a fallback decoder, by discarding the shot, by running error-correction cycles on code block $m+1$ to learn more about its errors, or by applying the provisional flip.

On flagged measurement rounds, one can first run Bootstrap$^+$ (see \cref{app:plus}), which screens syndromes and evaluates hypotheses similarly to Bootstrap, but for $(t+1)$-sparse explanations instead of $t$-sparse ones.
Bootstrap$^+$ either returns a flip, reports that no $(t+1)$-sparse explanation exists, or otherwise reports that the recent syndromes may have $(t+1)$-sparse explanations with different logical flips.
In the last two cases, the measurement round remains flagged.
The flip returned by Bootstrap$^+$, if any, replaces the provisional flip of Bootstrap.
If the actual fault is $(t+1)$-sparse and Bootstrap$^+$ returns a flip, then this flip is the logical flip induced by the actual fault.

The flagged measurement rounds on which Bootstrap$^+$ returns no flip, or all flagged measurement rounds if Bootstrap$^+$ is not used, can then be passed to a fallback decoder.
In the experiments of Ref.~\cite{omanakuttan2026magic} and in our numerical validation in \cref{sec:sim} below, we use a search-based fallback decoder that searches for $(t+1)$-sparse explanations of the recent syndromes in the same way that Bootstrap$^\mathrm{search}$ searches for $t$-sparse ones.
Unlike Bootstrap$^\mathrm{search}$, the search-based fallback decoder does not stop at the first explanation that it finds, but determines the predicted flips $\Pi$ of all $(t+1)$-sparse explanations (see \cref{app:pruning}).
If these predicted flips are all equal, the search-based fallback decoder returns their common value.
Otherwise, similarly to Bootstrap, the search-based fallback decoder returns the provisional flip $D(\sigma_m)$ and raises an erasure flag.
Unlike Bootstrap$^+$, the search-based fallback decoder is not guaranteed to return the logical flip induced by the actual fault when this fault is $(t+1)$-sparse, because the predicted flip of a $(t+1)$-sparse explanation can differ from its logical flip.
The search-based fallback decoder examines $O(n^{2t+2})$ equivalence classes and makes $O(n^{2t+2})$ queries to the inner decoder (see \cref{prop:search-cost}).

\section{Numerical validation}
\label{sec:sim}

Here we check numerically, for two small codes, that Bootstrap preserves the circuit distance of the $T$ sequence, meaning that its logical error rate and discard rate are $O(p^{t+1})$.
Our simulations use the intentionally simple and pessimistic noise model and DEM of \cref{sec:model}, with $\sim n^2$ independent error mechanisms per code block.
In practice, post-selection when preparing $\ket{T}$ would suppress most of these errors.
The simulations therefore test only the scaling with $p$.
In particular, their absolute logical error and discard rates are not estimates of performance on hardware.

We simulate a $T$ sequence with the $\params{7,1,3}$ Steane code ($t=1$) and the $\params{17,1,5}$ 4.8.8 color code ($t=2$) using \texttt{Stim}~\cite{gidney2021stim}, replacing every $\ket{T}$ by $\ket{+}$ as in \cref{sec:model}.
Each shot runs the $R_*(t)-2$ warm-up injections of \cref{sec:warmup} (one for $t=1$, two for $t=2$) followed by ten proxy $T$-gate injections, and ends with a logical $X$-basis measurement of the last code block.
In hardware, the feedforward $S^\dag$ gates are placed according to uniformly random logical outcomes, so we likewise choose the bits $s_k$ of the code blocks after the warm-up injections uniformly at random.
Each choice of the bits $s_k$ defines a fixed \texttt{Stim} circuit with one observable per measurement round, as in \cref{eq:t_seq_obs}, which we simulate and decode with \texttt{Sinter}.

We simulate Bootstrap, both alone and followed by the search-based fallback decoder of \cref{sec:fallback} (without Bootstrap$^+$).
Note that Bootstrap and Bootstrap$^\mathrm{search}$ (see \cref{sec:search}) have the same output on every possible input for the codes simulated here, which can be verified exhaustively.
An erasure flag from Bootstrap alone, or from the fallback decoder when it is used, contributes to a discard rate rather than the logical error rate.
As a baseline, we also decode each measurement round $m$ with the inner decoder alone, which returns $D(\sigma_m)$ (see \cref{sec:queries}).
For reference, we also decode with Frontier~\cite{leverrier2026approximating}, a general-purpose decoder that approximates optimal decoding by pruned dynamic programming, which we run with score gap $\Delta=32$ and cap $K=1024$ on the number of retained states.
At each round $m$, Frontier decodes the DEM of \cref{sec:model} restricted to the same recent syndromes as Bootstrap.

\begin{figure}
  \centering
  \includegraphics{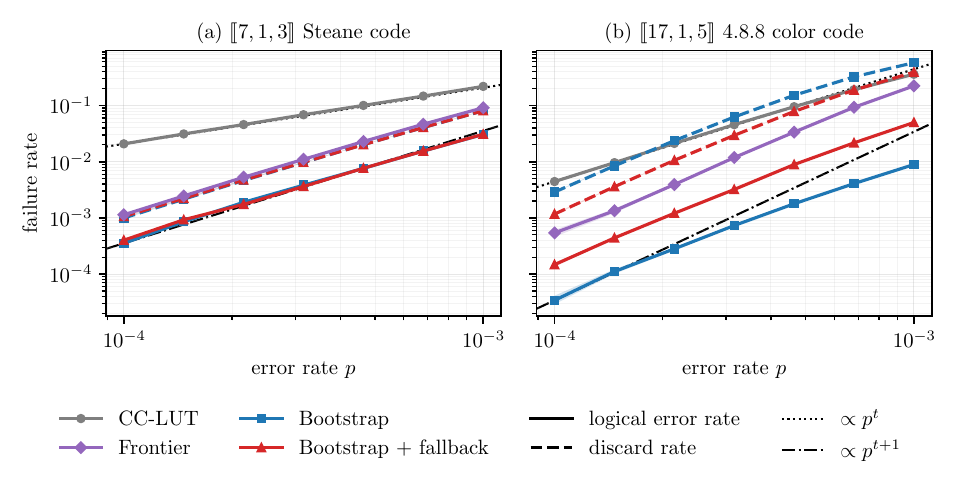}
  \caption{%
    Logical error rates (solid lines) and discard rates (dashed lines) as a function of the physical error rate $p$, for (a) the $\params{7,1,3}$ Steane code and (b) the $\params{17,1,5}$ 4.8.8 color code.
    ``CC-LUT'' indicates the code-capacity lookup table that is used as the inner decoder of Bootstrap, and ``fallback'' refers to the search-based fallback decoder described in \cref{sec:fallback}.
    Shaded bands show $68\%$ confidence intervals, obtained by resampling $S^\dag$-gate placement bits $s_k$.
  }
  \label{fig:sim}
\end{figure}

For each code, error rate $p$, and decoder, we average over $1000$ choices of the bits $s_k$ (except the 4.8.8 code with Frontier, which gets only $100$ choices), with $1000$ shots each.
We report the logical error rate, which is the fraction of unflagged shots in which the decoder mispredicted at least one logical flip, and, where applicable, the discard rate, which is the fraction of shots discarded because of an erasure flag.
\cref{fig:sim} shows that, for both codes, the logical error rate of the inner decoder alone is parallel to $p^t$, indicating that the inner decoder alone does not preserve the circuit distance.
The logical error rate of Frontier is parallel to $p^{t+1}$ at small $p$, as are the logical error and discard rates of Bootstrap, indicating that Bootstrap preserves the circuit distance.

\section{Discussion}
\label{sec:discussion}

We have presented the Bootstrap decoder for the $T$-gate injection sequence of synthesized $\mathrm{SU}(2)$ gates in transversal architectures based on self-dual codes.
Here we discuss limitations of Bootstrap and directions for future work.

\paragraph{Probability-aware decoding.}
Bootstrap uses the primitive error mechanisms of a $T$-sequence DEM, but uses no information about their prior probabilities.
Knowing only about error mechanisms is sufficient to achieve $O(p^{t+1})$ failure rates when errors occur independently with probability $O(p)$, but leaves ample room for improvement.
Even the restriction to $t$-sparse faults is not optimal: a $t$-sparse fault may have $t+1$ errors, for example, and be less likely than a $(t+1)$-sparse fault with the same number of errors and the opposite induced logical flip.
Incorporating prior probabilities into Bootstrap, both in its inner decoder and in the way it combines inner decoder queries, is therefore a natural direction for future work.

\paragraph{Hierarchical decoding.}
Measurement rounds on which Bootstrap raises an erasure flag can be passed to a later stage of a hierarchical decoder.
In the experiments of Ref.~\cite{omanakuttan2026magic}, a later stage was necessary to reduce erasure rates to acceptable levels.
The search-based fallback decoder used in Ref.~\cite{omanakuttan2026magic} (see \cref{sec:fallback}) examines $O(n^{2t+2})$ equivalence classes of faults, which is practical for the small codes considered in this work but does not scale to larger codes.
Bootstrap$^+$ (see \cref{app:plus}) avoids a search over $n^{O(t)}$ faults and could therefore serve as a scalable later stage, but we do not know whether it would have sufficiently reduced erasure rates in the work of Ref.~\cite{omanakuttan2026magic}.
Designing and testing a scalable fallback to Bootstrap, and deciding the actions of a controller while the later stage decodes, are left to future work.

\paragraph{Modular decoding.}
In a logical circuit expressed in a Clifford$+\mathrm{SU}(2)$ gate set, Bootstrap could decode the $\mathrm{SU}(2)$ gates, while other decoders decode the Clifford parts of the circuit.
As in modular decoding~\cite{bombin2023modular}, these decoders must then be ``stitched'' together at the boundaries of each $\mathrm{SU}(2)$ gate.
A straightforward way to do so may be to add ``cool-down'' injections (error-correction cycles) at the end of an $\mathrm{SU}(2)$ gate, mirroring the warm-up injections of \cref{sec:warmup}.
Alternatively, it may be possible to eliminate both warm-up and cool-down injections by passing appropriate data between the decoders.
We leave open the question of how to decode the Clifford parts of a logical circuit, and what data needs to be passed between decoders.

\paragraph{Different implementations of rotation gates.}
Bootstrap decodes $\mathrm{SU}(2)$ gates synthesized as a sequence of $T$-gate injections onto one logical qubit.
Other synthesis methods, such as mixed-fallback~\cite{kliuchnikov2023shorter} and catalyzed synthesis~\cite{motlagh2026cheaper}, can achieve lower expected $T$ counts, and may additionally involve ancilla or catalyst qubits, as well as branching that depends on measurement outcomes.
Moreover, a logical qubit that waits for its next $\ket{T}$ state could undergo additional cycles of error correction, such as Steane~\cite{steane1997active}, Shor~\cite{shor1996fault}, hybrid~\cite{huang2021between, rodatz2025fault}, or superdense~\cite{gidney2023new, lavasani2026quantum} syndrome extraction, which would add syndromes and error mechanisms to the DEM of \cref{sec:model}.
Extending Bootstrap to these implementations requires accounting for additional syndromes, interactions with ancilla or catalyst qubits, and branching that depends on measurement outcomes.

\paragraph{Multi-qubit and non-SWEL codes.}
Bootstrap applies to self-dual codes with one logical qubit per code block, in which the logical $S$ gate is transversal.
The general approach of Bootstrap, building a decoder for composite logical primitives from a single-block code-capacity decoder, may extend beyond these codes in two directions.
First, in multi-qubit $\params{n,k,d}$ codes with $k>1$, the feedforward $S^\dag$ gates of a logical $T^{\otimes k}$ gate must act on a subset of logical qubits that depends on real-time measurement outcomes.
These addressable gates may be implemented, for example, by injecting logical resource states~\cite{sullivan2026injection}, whose preparation and consumption a decoder would have to account for.
In multi-qubit SWEL codes, transversal $S$ gates can simplify this injection, and the compilation of logical circuits more broadly~\cite{tansuwannont2025clifford, sullivan2026injection}.
As in the $T$ sequence considered in this work, however, decoding circuits with transversal $S$ gates may require comparing syndromes across measurement rounds.
Second, codes that are not SWEL generally lack transversal $S$ gates.
However, non-SWEL codes such as the surface code can have fold-transversal $S$ gates~\cite{moussa2016transversal, breuckmann2024fold}, and it may be possible for decoders of circuits with these gates to borrow ideas from Bootstrap to leverage code-capacity decoders.

\cref{app:open} discusses additional open technical questions about Bootstrap, mostly concerning its blind spots and reducing its failure rate at order $p^{t+1}$.

\section*{AI usage}

The main text of this paper and \cref{app:plus} were written by and for humans, albeit with the use of AI agents for drafting, editing, and review.
The other appendices were written by and for AI agents, under the instruction and guidance of the authors, to help reproduce this work.
The authors take full responsibility for the content of this paper.

\clearpage

\bibliographystyle{apsrev4-2-author-truncate}
\bibliography{main.bib}

\appendix
\crefalias{section}{appendix} 
\crefalias{subsection}{subappendix}

\section{Bootstrap\texorpdfstring{$^+$}{+}}
\label{app:plus}

When Bootstrap raises an erasure flag at a measurement round, the recent syndromes have no $t$-sparse explanation, but they may still have $(t+1)$-sparse explanations.
Unlike $t$-sparse explanations of recent syndromes, $(t+1)$-sparse explanations can induce different logical flips.
Bootstrap$^+$ tries to identify when all $(t+1)$-sparse explanations induce the same logical flip, and to return this flip.

To this end, Bootstrap$^+$ evaluates hypotheses similarly to Bootstrap, but with $t+1$ in place of $t$.
The upper bounds $\mathrm{ub}_K^\theta$ on the weights $\abs{\zeta_K}$ are larger with $t\to t+1$, so fewer query sets satisfy the condition of \cref{def:trust} with these larger upper bounds (see \cref{lem:bounds}).
Bootstrap$^+$ therefore replaces the notion of trust with the weaker notion of \emph{acceptance}, which requires an extended inner decoder $(D,w,\bar w)$.
Given a syndrome $\sigma$, the extended inner decoder also returns the minimum weight $\bar w(\sigma)$ of a vector $e$ with $He=\sigma$ and $L\cdot e\ne D(\sigma)$.
\begin{definition}[Query sets accepted by a hypothesis]\label{def:accepted}
  For an integer bound $b\ge t$, a query set $K$ is \emph{accepted by} hypothesis $\theta$ at bound $b$ if $\mathrm{ub}_K^{\theta,b}<\bar w(\sigma_K)$, where $\mathrm{ub}_K^{\theta,b}$ is given by \cref{eq:ub} with $b$ in place of $t$.
\end{definition}
If a query set $K$ is accepted by a hypothesis $\theta$ at bound $b$, and $\theta$ describes a $b$-sparse explanation of the recent syndromes, then the flip $D(\sigma_K)$ is correct for this explanation (see \cref{lem:accepted}).
Being accepted is a weaker condition than the condition of \cref{def:trust} with the same upper bound: since $w(\sigma)+\bar w(\sigma)\ge d>2t$, the inequality $\mathrm{ub}_K^{\theta,b}\le2t-w(\sigma_K)$ implies $\mathrm{ub}_K^{\theta,b}<\bar w(\sigma_K)$.
Altogether, Bootstrap$^+$ proceeds as follows.
\begin{algorithm}[Bootstrap$^+$]\label{alg:plus}
  Let $R=R_*(t)$ (see \cref{eq:geometry}).

  \emph{Offline.} For every size of the decoding region and every choice of $S^\dag$-gate placement bits for recent code blocks, compute the following:
  \begin{itemize}
    \item The maximal bound vectors of $(t+1)$-sparse fault configurations (see \cref{def:bound}).
    \item The bounds $\mathrm{ub}_K^{\theta,t+1}$ and $\mathrm{lb}_K^{\theta,t+1}$ of \cref{eq:ub,eq:lb} with $t+1$ in place of $t$ for every query set $K$ and every hypothesis $\theta$ that describes $(t+1)$-sparse faults.
  \end{itemize}

  \emph{Online.} At measurement round $m$, given the recent syndromes $\sigma_a,\ldots,\sigma_m$ and the $S^\dag$-gate placement bits $s_a,\ldots,s_m$ of the recent code blocks $\R=\set{a,\ldots,m}$ (see \cref{def:geometry,def:sparse}):
  \begin{enumerate}[label=\arabic*.,ref=\arabic*]
    \item\label{plus:query} For every query set $K\subseteq\R$, query the extended inner decoder at $\sigma_K=\sum_{k\in K}\sigma_k$ to obtain $D(\sigma_K)$, $w(\sigma_K)$, and $\bar w(\sigma_K)$.
    \item\label{plus:screen} If no maximal bound vector $g$ satisfies $w(\sigma_K)\le g_K$ for every query set $K$, report that no $(t+1)$-sparse explanation exists.
    \item\label{plus:evaluate} Otherwise, apply \cref{alg:evaluate} to every hypothesis $\theta$ that describes $(t+1)$-sparse faults, that is, with $\theta_Q=\sum_{k\in Q}\theta_k\le t+1$ for every uniqueness window $Q$, with $\mathrm{ub}_K^{\theta,t+1}$ and $\mathrm{lb}_K^{\theta,t+1}$ in place of $\mathrm{ub}_K^\theta$ and $\mathrm{lb}_K^\theta$, and with the query sets accepted by $\theta$ at bound $t+1$ in place of the query sets trusted by $\theta$.
      Collect all candidate flips into a set $\Phi$.
    \item\label{plus:return} If $\Phi=\set{f}$ for a single bit $f$ and every hypothesis that passes \cref{alg:evaluate} has a candidate flip, return $f$; if \cref{alg:evaluate} rules out every hypothesis, report that no $(t+1)$-sparse explanation exists; otherwise, report that the $(t+1)$-sparse explanations of the recent syndromes may have different logical flips.
  \end{enumerate}
\end{algorithm}
Bootstrap$^+$ comes with the following guarantees and costs (see \cref{app:plus-proofs}):
\begin{itemize}
  \item If Bootstrap$^+$ returns a flip, this flip is the logical flip of every $(t+1)$-sparse explanation of the recent syndromes.
  \item If Bootstrap$^+$ reports that no $(t+1)$-sparse explanation exists, none exists.
  \item At each measurement round, apart from the queries to the extended inner decoder, Bootstrap$^+$ performs a number of primitive operations (see \cref{tab:costs}) that is bounded by a function of $t$.
\end{itemize}

\section{Proof of flip uniqueness}
\label{app:proof}

This appendix proves \cref{thm:flip}, which states that all $t$-sparse explanations of the recent syndromes at a measurement round have the same logical flip.
The proof rests on \cref{prop:counts}, a statement about counts of errors in the uniqueness windows that follows from \cref{eq:geometry} and that \cref{app:direct} also uses.
By \cref{prop:counts}, applied to the $X\otimes Z$ errors of two $t$-sparse explanations, the set $\set{m}$ is the symmetric difference of intervals of recent code blocks over each of which the images of the two explanations sum to a vector with zero syndrome and weight at most $2t$.
The two logical flips are therefore equal by \cref{eq:distance}.
The last paragraph extends \cref{thm:flip} from $R=R_*$ to every $R\ge R_*$.
Independently of this appendix, \cref{lem:sound} and the form of \cref{thm:flip} for predicted flips, under \cref{eq:inner}, were also formalized and machine-checked in the Lean proof assistant for rounds $m\ge R_*$ and every $R\ge R_*$; together, they imply \cref{thm:flip} for these rounds.
This formalization is not publicly available, and none of our results depend on it.

\paragraph{Conventions.}
These conventions hold in this and all later appendices.
The \emph{true flip} of a fault at round $m$ is its logical flip $L\cdot\zeta_m$.
We write $\oplus$ for addition modulo 2 and $+$ for integer addition, in which bits count as the integers $0$ and $1$.
A negative index $k<0$ denotes a formal code block, which does not exist, and we set $x_k=z_k=0$ and $s_k=0$ for it.
The \emph{edge} of a coupling error between code blocks $k-1$ and $k$ is the pair $(k-1,k)$; by \cref{def:fault}, the coupling error acts on both code blocks of its edge.
Unless stated otherwise, $R=R_*(t)$, and $s_k=0$ for $k\le R_*-2$ as in \cref{thm:flip}.
A \emph{bulk round} is a measurement round $m\ge R_*$, whose decoding region consists of all $R+2$ code blocks $m-R,\ldots,m+1$.
A \emph{round type} is a size of the decoding region, as in the offline step of \cref{alg:bootstrap}.
Each measurement round $m<R$ has a round type of its own, and all bulk rounds share one round type, since their query sets, decoding regions, uniqueness windows, and effects of errors agree up to translation.
For a fault $F$, $\theta(F)$ is the hypothesis whose entry $\theta_k(F)$, for $k\in\R$, is the number of $X\otimes Z$ errors of $F$ on code block $k$, so that $\theta(F)$ describes $F$ in the sense of \cref{def:hypothesis}.
For an integer $b\ge t$, a \emph{hypothesis at bound $b$} is a hypothesis $\theta$ with $\theta_Q\le b$ for every uniqueness window $Q$.
So step~\ref{boot:evaluate} of \cref{alg:bootstrap} evaluates the hypotheses at bound $t$, and $\theta(F)$ is a hypothesis at bound $b$ for every fault $F$ that is $b$-sparse at round $m$.

\paragraph{Consequences of \cref{eq:geometry}.}
By \cref{eq:geometry}, $W$ and $R$ satisfy
\begin{align}
  \label{eq:criterion}
  \begin{gathered}
    R\ge3,\qquad \mathrm{Fib}_{R+2}\ge2t+2,\\
    \text{and either}\quad W=R+2,\quad\text{or}\quad W=R+1\ \text{and}\ \mathrm{Fib}_{R+1}=2t+1.
  \end{gathered}
\end{align}
Indeed, if $\mathrm{Fib}_W\ge2t+2$, then $W=R+2$.
Otherwise, $W=R+1$, $\mathrm{Fib}_{R+1}=\mathrm{Fib}_W=2t+1$, and $\mathrm{Fib}_{R+2}=2t+1+\mathrm{Fib}_R\ge2t+2$.
Moreover, $W\ge4$ because $\mathrm{Fib}_3=2<2t+1$, and $R\ge3$ because $\mathrm{Fib}_{R+2}\ge2t+2\ge4>\mathrm{Fib}_4$.
Since $W\ge R+1$, the decoding region of every measurement round, which has at most $R+2$ code blocks, has at most two uniqueness windows, and each of them contains every recent code block.

\paragraph{Coefficients of intervals.}
Let $[i,j]$ denote the set of integers from $i$ to $j$.
An interval $J=[i,j]$ of recent code blocks is a query set, with the synthetic error $\zeta_J$ and the coefficients $\alpha_k$, $\beta_k$, and $\gamma_k$ of \cref{eq:coeffs}.
The \emph{collar} of $J$ consists of the code blocks of the decoding region from $i-1$ to $j+1$.
For $k\ge0$, the coefficients $\alpha_k$ and $\beta_k$ vanish outside the collar of $J$, and $\gamma_k=1$ on the collar outside $J$.
Inside $J$, a singleton has $\gamma_i=1+s_i$, and a longer interval has $\gamma_i=2-s_i$, $\gamma_j=2-s_j$, and $\gamma_k=1+s_k$ for $i<k<j$.
So, for $k\ge0$, $\gamma_k\ge1$ exactly on the collar.

\paragraph{A statement about counts.}
The \emph{support} of a query set $K$ is the support of its coefficients $\gamma_k$, that is, the set of code blocks $k\ge0$ with $\gamma_k\ge1$.
A \emph{cover} of $K$ is a set $C$ of uniqueness windows whose union contains the support of $K$, as in \cref{eq:ub}.
A cover is nonempty because $\gamma_k\ge1$ on $K$.
For an integer $b$, a vector $c$ of nonnegative integers $c_k$, one for each code block $k$, a query set $K$, and a cover $C$ of $K$, let
\begin{align}
  \label{eq:countbound}
  \mathrm{ub}_b(K,C;c)=\sum_kc_k\gamma_k+\sum_{Q\in C}\bigl(b-c_Q\bigr),
\end{align}
with $c_Q=\sum_{k\in Q}c_k$, so that $\mathrm{ub}_K^\theta$ of \cref{eq:ub} is the minimum of $\mathrm{ub}_t(K,C;\theta)$ over the covers $C$ of $K$.
A \emph{count vector} is a vector $c$ of nonnegative integers $c_k$, one for each code block $k$, that is zero outside the recent code blocks and has $c_Q\le2t$ for every uniqueness window $Q$ of round $m$.
For a count vector $c$, an interval $J$ of recent code blocks is \emph{$c$-light} if $\mathrm{ub}_{2t}(J,C;c)\le2t$ for some cover $C$ of $J$.
If a uniqueness window $Q$ contains the collar of $J=[i,j]$, then $\set{Q}$ is a cover of $J$, and since $\gamma_k\ge1$ exactly on the collar,
\begin{align}
  \label{eq:interval}
  \mathrm{ub}_{2t}(J,\set{Q};c)=2t+\sum_{k:\gamma_k=2}c_k-\sum_{k\in Q\setminus[i-1,j+1]}c_k,
\end{align}
so that $J$ is $c$-light whenever the first sum is at most the second.
\begin{proposition}
  \label{prop:counts}
  Let $R=R_*(t)$, let $s_k=0$ for every code block $k\le R_*-2$, and let $m$ be any measurement round.
  Then, for every count vector $c$ of measurement round $m$, the set $\set{m}$ is the symmetric difference of $c$-light intervals of recent code blocks.
\end{proposition}
\begin{proof}
  We first take a bulk round $m$, whose decoding region consists of the code blocks $m-R,\ldots,m+1$.
  Reindex these code blocks by $0,\ldots,R+1$, so that the recent code blocks are $1,\ldots,R$ and $m=R$.
  By \cref{eq:criterion}, either $W=R+1$ and the uniqueness windows are $Q_0=[0,R]$ and $Q_1=[1,R+1]$, or $W=R+2$ and the whole decoding region is the only uniqueness window, $Q_0=Q_1=[0,R+1]$.
  Every uniqueness window contains the recent code blocks, so $c_{\le R}\le2t$, where $c_{\le k}=c_1+\cdots+c_k$ and $c_{\le0}=0$.
  Call an interval \emph{light} if it is $c$-light and \emph{heavy} otherwise.
  Identify each subset of $[1,R]$ with its indicator vector in $\F_2^R$.
  A vector of $\F_2^R$ lies outside the span of a set of vectors exactly when some vector has inner product $1$ with it and $0$ with every vector of the set.
  So it suffices to find, for every set $K\subseteq[1,R]$ that contains $R$, a light interval that meets $K$ in exactly one code block.

  Fix such a set $K$.
  A singleton $\set{j}$ with $j\in K$ meets $K$ once, so we may assume that every such singleton is heavy.
  The collar of every singleton lies in $Q_0$ or $Q_1$.
  A singleton $\set{j}$ with $s_j=0$ has no code block with $\gamma_k=2$, so $\set{j}$ is light by \cref{eq:interval}.
  Hence $s_j=1$ for every $j\in K$, and by \cref{eq:interval} the heavy singleton $\set{j}$ satisfies
  \begin{align}
    \label{eq:crowd}
    c_j\ge1+\sum_{k\in Q\setminus[j-1,j+1]}c_k
  \end{align}
  for every uniqueness window $Q$ that contains the collar of $\set{j}$.
  Suppose that $j,j'\in K$ with $j'\ge j+2$.
  The uniqueness window $Q_0$ contains the collar of $\set{j}$ and code block $j'$, so \cref{eq:crowd} gives $c_j\ge c_{j'}+1$.
  The uniqueness window $Q_1$ contains the collar of $\set{j'}$ and code block $j$, so \cref{eq:crowd} gives $c_{j'}\ge c_j+1$.
  These two inequalities contradict each other.
  Hence $K=\set{R}$ or $K=\set{R-1,R}$.
  Let $j_*=\min K$, so that $j_*\ge R-1\ge2$ and every interval that ends at $j_*$ meets $K$ exactly once.

  \emph{Case 1: $s_i=1$ for some $i$ with $2\le i<j_*$.}
  Let $i$ be the largest such code block.
  The interval $J=[i,j_*]$ has $\gamma_i=2-s_i=1$, $\gamma_{j_*}=2-s_{j_*}=1$, and $\gamma_k=1+s_k=1$ for $i<k<j_*$, so no code block has $\gamma_k=2$.
  Since $i\ge2$, the collar $[i-1,j_*+1]$ lies in $Q_1$, so $J$ is light by \cref{eq:interval}.

  \emph{Case 2: $s_i=0$ for every $i$ with $2\le i<j_*$.}
  If some interval $[i,j_*]$ with $2\le i<j_*$ is light, this interval meets $K$ once.
  Otherwise, all these intervals are heavy, and the interval $[1,j_*]$, which also meets $K$ once, is light by the following argument.
  For $2\le i<j_*$, code block $i$ is the only code block with $\gamma_k=2$ for the interval $[i,j_*]$, and $Q_1$ contains the collar of $[i,j_*]$ and the code blocks $1,\ldots,i-2$.
  So $c_i\ge c_{\le i-2}+1$ by \cref{eq:interval}.
  By \cref{eq:crowd} in $Q_1$, the same inequality holds for $i=j_*$, and, if $j_*=R-1$, also for $i=R$.
  Thus $c_{\le k}\ge c_{\le k-1}+c_{\le k-2}+1$ for $2\le k\le R$.
  Induction on $k$, from $c_{\le0}=0$ and $c_{\le1}=c_1$, gives $c_{\le k}\ge c_1\mathrm{Fib}_k+\mathrm{Fib}_{k+1}-1$ for $1\le k\le R$.
  Since $c_{\le R}\le2t\le \mathrm{Fib}_{R+2}-2=\mathrm{Fib}_R+\mathrm{Fib}_{R+1}-2$ by \cref{eq:criterion}, it follows that $c_1=0$.
  If $W=R+1$, then $\mathrm{Fib}_{R+1}=2t+1$ by \cref{eq:criterion}, so $c_{\le R}\ge \mathrm{Fib}_{R+1}-1=2t$, and hence $c_{\le R}=2t$.
  Now $J=[1,j_*]$ has $s_k=0$ for $1<k<j_*$ and $s_{j_*}=1$, so only code block $1$ can have $\gamma_k=2$, and $c_1=0$.
  If $j_*=R-1$ or $W=R+2$, then $Q_0$ contains the collar of $J$, so $J$ is light by \cref{eq:interval}.
  Otherwise, $j_*=R$ and $W=R+1$, so $\gamma_k=1$ for $2\le k\le R$, and the cover $\set{Q_0,Q_1}$ has $\mathrm{ub}_{2t}(J,\set{Q_0,Q_1};c)=\sum_{k=2}^{R}c_k+2(2t-c_{\le R})=2t$.

  \emph{The first rounds of a $T$ sequence.}
  We return to the indexing of the main text.
  At a round $m\le R_*-2$, we have $s_m=0$, so $\gamma_k\le1$ for $J=\set{m}$.
  The decoding region $0,\ldots,m+1$ has fewer than $W$ code blocks, so it is the only uniqueness window $Q$, and $\mathrm{ub}_{2t}(\set{m},\set{Q};c)\le c_Q+2t-c_Q=2t$.
  At round $R_*-1$, the decoding region $\mathcal{D}=\set{0,\ldots,R_*}$ has at most $W$ code blocks and is the only uniqueness window.
  Adding a formal code block $-1$ with $c_{-1}=0$ gives the decoding region of a bulk round, with the same recent code blocks and coefficients.
  The uniqueness windows $Q'$ of this extended decoding region all contain the recent code blocks, so that $c_{Q'}=c_{\mathcal{D}}\le2t$ and $c$ is a count vector for the extended decoding region.
  By the argument for bulk rounds, $\set{m}$ is therefore the symmetric difference of intervals that are $c$-light in the extended decoding region.
  For each of these intervals $J$, the set $\set{\mathcal{D}}$ is a cover with $\mathrm{ub}_{2t}(J,\set{\mathcal{D}};c)=\sum_kc_k\gamma_k+2t-c_{\mathcal{D}}$, whereas every cover in the extended decoding region contains at least one window, and each of its windows contributes $2t-c_{\mathcal{D}}\ge0$.
  Hence each of these intervals $J$ is $c$-light in $\mathcal{D}$.
\end{proof}

\paragraph{Proof of \cref{thm:flip}.}
Consider two faults $F$ and $F'$ that are $t$-sparse at round $m$ and yield the same recent syndromes, and let $\zeta_k=\zeta_k(F)$ and $\zeta'_k=\zeta_k(F')$ be their images.
For an interval $J$ of recent code blocks, let $y_J=\bigoplus_{l\in J}(\zeta_l\oplus\zeta'_l)$, which satisfies $Hy_J=0$, since the two faults yield the same recent syndromes.
By \cref{eq:distance}, the true flips of the two faults are equal if $\set{m}$ is the symmetric difference of intervals $J_1,\ldots,J_q$ with $\abs{y_{J_i}}\le2t$, since then $L\cdot(\zeta_m\oplus\zeta'_m)=L\cdot(y_{J_1}\oplus\cdots\oplus y_{J_q})=0$.

Let $\theta$ and $\theta'$ be the hypotheses that describe $F$ and $F'$ (see \cref{def:hypothesis}).
Since both faults are $t$-sparse, $\theta_Q+\theta'_Q\le2t$ for every uniqueness window $Q$, so $c=\theta+\theta'$ is a count vector.
Let $J$ be an interval of recent code blocks with a cover $C$.
Since both faults are $t$-sparse and reproduce the recent syndromes, part~\ref{ub:upper} of \cref{lem:bounds} gives $\abs{\zeta_J(F)}\le\mathrm{ub}_J^\theta\le\mathrm{ub}_t(J,C;\theta)$, and likewise $\abs{\zeta_J(F')}\le\mathrm{ub}_t(J,C;\theta')$.
Since $y_J=\zeta_J(F)\oplus\zeta_J(F')$, it follows from \cref{eq:countbound} that $\abs{y_J}\le\mathrm{ub}_{2t}(J,C;c)$.
So $\abs{y_J}\le2t$ for every $c$-light interval $J$, and the true flips are equal by \cref{prop:counts}.

\paragraph{Reading more rounds.}
For $R>R_*$, the decoding region of round $m$ for $R_*$ lies in that for $R$, and every uniqueness window of round $m$ for $R_*$ is also one for $R$.
Indeed, if the decoding region for $R_*$ has at least $W$ code blocks, each of its uniqueness windows consists of $W$ consecutive code blocks of the decoding region for $R$.
Otherwise, the decoding region for $R_*$ has fewer than $W\le R_*+2$ code blocks, so it starts at code block $0$, as does the decoding region for $R$, and the two decoding regions coincide.
Hence two faults that are $t$-sparse at round $m$ and yield the same recent syndromes for $R$ are also $t$-sparse and yield the same recent syndromes for $R_*$, so their true flips are equal.

\section{Decoding from sums of syndromes}
\label{app:direct}

This appendix proves part~\ref{direct:explained} of \cref{thm:direct}: if the recent syndromes have a $t$-sparse explanation, Bootstrap returns the common logical flip of these explanations without an erasure flag.
The proof rests on \cref{thm:single}, which applies \cref{prop:counts} to the sum of two hypotheses and shows that every hypothesis at bound $t$ that \cref{alg:evaluate} does not rule out has the true flip of each $t$-sparse explanation as its candidate flip.
\cref{cor:single} and \cref{lem:screen} then complete the proof.
Before \cref{thm:single}, the appendix shows that the flips of the inner decoder do not depend on the choice of minimum-weight error vectors (\cref{lem:ties}), bounds the number of query sets, and proves the claim of \cref{sec:queries} about rounds with $s_m=1$.
After the proof, it bounds the stored numbers and the operations of \cref{alg:bootstrap}, and ends with a blind spot of Bootstrap on the 6.6.6 color code and an exhaustive comparison of Bootstrap with Bootstrap$^\mathrm{search}$ on the Steane and 4.8.8 codes.
The notation is that of \cref{sec:decoder} and of the conventions of \cref{app:proof}.
In addition, $D_K=D(\sigma_K)$ and $w_K=w(\sigma_K)$ for a query set $K$.
\begin{lemma}\label{lem:ties}
  For every syndrome $\sigma\in\F_2^r$, the flip $D(\sigma)=L\cdot e_\sigma$ is the same for every minimum-weight error vector $e_\sigma$ with $He_\sigma=\sigma$, also when $w(\sigma)>t$, where \cref{eq:inner} does not apply.
\end{lemma}
\begin{proof}
  Two such error vectors differ by a vector $y$ of even weight with $Hy=0$.
  The rows of $H$ have even weight, because the code is self-dual, so the all-ones vector lies in the kernel of $H$.
  The all-ones vector has odd weight, because $n=2\operatorname{rank}H+1$ for a self-dual code with one logical qubit.
  The row space has codimension $n-2\operatorname{rank}H=1$ in the kernel, so every vector of even weight in the kernel lies in the row space.
  Hence $L\cdot y=0$, because $HL=0$, and $D(\sigma)$ does not depend on the choice of $e_\sigma$.
\end{proof}

\paragraph{Query sets.}
There are $2^{\abs{\R}}-1<2^R\le2^{W-1}<4(2t+1)^{\log_\varphi2}$ query sets, because $R\le W-1$ by \cref{eq:criterion}, and $\varphi^{W-3}\le \mathrm{Fib}_{W-1}<2t+1$ by $\mathrm{Fib}_j\ge\varphi^{j-2}$ and \cref{eq:geometry}.
For a query set $K$ with the coefficients $\alpha_k$, $\beta_k$, and $\gamma_k$ of \cref{eq:coeffs}, $\Gamma(K)\subseteq K$ is the set of code blocks with $\gamma_k=2$, on which an $X\otimes Z$ error contributes weight two to $\zeta_K$.
The synthetic errors of a family of query sets sum to $\zeta_m$ for every fault exactly when the indicator vectors of these query sets sum to $\chi_{\set{m}}$, that is, when the symmetric difference of the query sets is $\set{m}$.
If $s_m=1$, every family of query sets with symmetric difference $\set{m}$ contains a query set $K$ with $\Gamma(K)\ne\emptyset$.
Indeed, $\abs{\Gamma(K)}=\sum_{k\in K}\beta_k$ has the parity of $\sum_{k\in K}s_k$, since $\sum_{k\in K}([k-1\in K]+[k+1\in K])$ is even.
The parity of $\sum_{k\in K}s_k$ is additive under symmetric differences of query sets $K$.
So, since $s_m=1$, an odd number of the query sets of the family have odd $\abs{\Gamma(K)}$.

\needspace{4\baselineskip}
\paragraph{Candidate flips.}\leavevmode\par\nopagebreak\vspace{-0.5\baselineskip}
\begin{theorem}
  \label{thm:single}
  Let $F$ be a $t$-sparse explanation of the recent syndromes, and let $\theta$ be a hypothesis at bound $t$ that step~\ref{eval:weights} of \cref{alg:evaluate} does not rule out.
  Then $\set{m}$ is the symmetric difference of query sets $J_1,\ldots,J_q$ that are trusted by $\theta$ and whose flips are correct for $F$, that is, $D_{J_i}=L\cdot\zeta_{J_i}(F)$ for every $i$.
  Consequently, if step~\ref{eval:flips} of \cref{alg:evaluate} does not rule out $\theta$ either, \cref{alg:evaluate} returns the candidate flip $L\cdot\zeta_m(F)$ for $\theta$.
\end{theorem}
\begin{proof}
  Let $\theta'=\theta(F)$.
  The sum $c=\theta+\theta'$ is a count vector (\cref{app:proof}), since $\theta_Q+\theta'_Q\le2t$ for every uniqueness window $Q$.
  Every interval $J$ of recent code blocks with a cover $C$ satisfies $\mathrm{ub}_t(J,C;\theta)+\mathrm{ub}_t(J,C;\theta')=\mathrm{ub}_{2t}(J,C;c)$ by \cref{eq:countbound}, because $(t-\theta_Q)+(t-\theta'_Q)=2t-c_Q$.
  By \cref{prop:counts}, $\set{m}$ is the symmetric difference of intervals $J_1,\ldots,J_q$ with covers $C_i$ such that $\rho_i+\rho'_i=\mathrm{ub}_{2t}(J_i,C_i;c)\le2t$, where $\rho_i=\mathrm{ub}_t(J_i,C_i;\theta)$ and $\rho'_i=\mathrm{ub}_t(J_i,C_i;\theta')$.
  Since step~\ref{eval:weights} of \cref{alg:evaluate} does not rule out $\theta$, $w_{J_i}\le\mathrm{ub}_{J_i}^\theta\le\rho_i$.
  Moreover, $w_{J_i}\le\abs{\zeta_{J_i}(F)}\le\mathrm{ub}_{J_i}^{\theta'}\le\rho'_i$ by part~\ref{ub:upper} of \cref{lem:bounds}.
  Hence $\mathrm{ub}_{J_i}^\theta+w_{J_i}\le\rho_i+\rho'_i\le2t$, so $J_i$ is trusted by $\theta$, and $\abs{\zeta_{J_i}(F)}+w_{J_i}\le\rho'_i+\rho_i\le2t$, so $D_{J_i}$ is correct for $F$ by \cref{lem:combine}.
  If step~\ref{eval:flips} of \cref{alg:evaluate} does not rule out $\theta$, the rows $(\chi_{J_i},D_{J_i})$ of $M$ sum to $(\chi_{\set{m}},L\cdot\zeta_m(F))$, and since $(0,1)$ does not lie in the row space of $M$, no other vector $(\chi_{\set{m}},f)$ does, so step~\ref{eval:candidate} returns $L\cdot\zeta_m(F)$.
\end{proof}
\begin{corollary}
  \label{cor:single}
  If the recent syndromes have a $t$-sparse explanation $F$, then the set $\Phi$ of candidate flips of step~\ref{boot:evaluate} of \cref{alg:bootstrap} is $\set{L\cdot\zeta_m(F)}$.
\end{corollary}
\begin{proof}
  By \cref{thm:single}, every hypothesis at bound $t$ that \cref{alg:evaluate} does not rule out has the candidate flip $L\cdot\zeta_m(F)$, and by \cref{lem:evaluate}, \cref{alg:evaluate} does not rule out the hypothesis $\theta(F)$, which is a hypothesis at bound $t$.
\end{proof}
\begin{proof}[Proof of part~\ref{direct:explained} of \cref{thm:direct}]
  If the recent syndromes have a $t$-sparse explanation, step~\ref{boot:screen} of \cref{alg:bootstrap} raises no erasure flag by \cref{lem:screen}, and $\Phi=\set{f}$ by \cref{cor:single}, where $f$ is the true flip of every $t$-sparse explanation.
  So step~\ref{boot:return} of \cref{alg:bootstrap} returns $f$ without an erasure flag.
\end{proof}

\paragraph{Precomputation and cost.}
The integers that the offline step of \cref{alg:bootstrap} stores lie in the ranges that determine their numbers of bits in \cref{tab:costs}: entries of maximal bound vectors and upper bounds $\mathrm{ub}_K^\theta$ lie in $[0,2t]$, and the stored lower bounds $\max\set{0,\mathrm{lb}_K^\theta}$ lie in $[0,2]$.
Indeed, each of the at most two uniqueness windows contains every recent code block, as noted after \cref{eq:criterion}, so $\mathrm{ub}_K^\theta\le2t$, and every entry of the bound vector of a $t$-sparse configuration is at most $2t$, because a coupling error contributes $\omega_k\cdot\tau\in\set{0,1}$, the inner product over $\F_2$, a single-block error contributes more than $1$ only if it lies on a recent code block, and the uniqueness windows cover the decoding region and contain at most $t$ errors each.
Moreover, $\mathrm{lb}_K^\theta\le\hat\gamma_K^\theta\le2$, because $\mathrm{ub}_K^\theta\ge\hat\gamma_K^\theta$ by \cref{eq:ub}.
At each measurement round, Bootstrap forms the $2^{\abs{\R}}-1$ sums $\sigma_K$, compares the weights $w_K$ with every maximal bound vector and, for each hypothesis $\theta$ at bound $t$, with $\mathrm{lb}_K^\theta$ and $\mathrm{ub}_K^\theta$, and performs one Gaussian elimination of at most $2^{\abs{\R}}-1$ rows of $\abs{\R}+1$ bits for each hypothesis, so the number of its primitive operations, apart from the queries to the inner decoder, is bounded by a function of $t$.
If one primitive operation is counted for each XOR that forms a sum $\sigma_K$, for each comparison of a weight $w(\sigma_K)$ with an entry of a maximal bound vector, with $\mathrm{lb}_K^\theta$, or with $\mathrm{ub}_K^\theta$, for each comparison of $\mathrm{ub}_K^\theta$ with $2t-w(\sigma_K)$, which decides whether $K$ is trusted by $\theta$, and for each of the at most $\abs{\R}$ XORs that reduce a row of $M$, then this number is at most $(2^{\abs{\R}}-\abs{\R}-1)+(N_g+(\abs{\R}+3)N_\theta)(2^{\abs{\R}}-1)$, where $N_g$ is the number of maximal bound vectors and $N_\theta=\binom{\abs{\R}+t}{t}$ the number of hypotheses at bound $t$.
For $\abs{\R}=R_*$ and the largest $N_g$ over the bits $s_k$, this bound gives the numbers of primitive operations in \cref{tab:costs}.

\paragraph{A blind spot of Bootstrap.}
Take the $\params{19,1,5}$ 6.6.6 color code with $t=2$ and $R=4$, the parity-check matrix and logical operator of \cref{tab:matrices}, and a bulk round $m\ge6$ with $(s_{m-3},\ldots,s_m)=(1,1,0,0)$.
The inputs $(\sigma_{m-3},\ldots,\sigma_m)=(33,288,10,0)$ and $(129,16,18,0)$, written as integers as in \cref{tab:matrices}, have the same outputs $(D_K,w_K)$ for all $15$ query sets, for every choice of the minimum-weight error vectors that define $D$ (\cref{lem:ties}).
On both inputs, step~\ref{boot:screen} of \cref{alg:bootstrap} raises no erasure flag and $\Phi=\set{0}$.
The second input has a $2$-sparse explanation by \cref{eq:syndrome}, a single-block error on code block $m-3$ with its Pauli $X$ on qubit $9$ and its Pauli $Z$ on qubit $0$, and one on code block $m-2$ with its Pauli $X$ on qubit $6$ and its Pauli $Z$ on qubit $13$, whereas the first input has none, which can be verified by an exhaustive search over the $2$-sparse faults.
So round $m$, with the first input, is a blind spot of Bootstrap.
\begin{table}
  \centering
  \caption{%
    Parity-check matrices $H$ and logical operators $L$ of two color codes.
    The columns are the qubits $0,\ldots,n-1$, from left to right, and a syndrome is written as the integer whose bit $i$ is the outcome of row $i$ of $H$, counting the rows from $i=0$ at the top.
  }
  \label{tab:matrices}
  \begin{tabular}{cc}
    \toprule
    $\params{17,1,5}$ 4.8.8 color code & $\params{19,1,5}$ 6.6.6 color code\\
    \midrule
    \texttt{00000100010110000} & \texttt{1110100000000000000}\\
    \texttt{00000000101001010} & \texttt{0001011011001000000}\\
    \texttt{00010001000000101} & \texttt{0000000100010010100}\\
    \texttt{00100010000000101} & \texttt{0111010000000000000}\\
    \texttt{00001111101100001} & \texttt{0000001001100100000}\\
    \texttt{01001000001001000} & \texttt{0000000010011011010}\\
    \texttt{00000000110100010} & \texttt{0010110110010000000}\\
    \texttt{10110000000000100} & \texttt{0000000001001101000}\\
    & \texttt{0000000000000010111}\\
    \midrule
    $L=$ \texttt{00000011001001001} & $L=$ \texttt{0000000000100101011}\\
    \bottomrule
  \end{tabular}
\end{table}

\paragraph{An exhaustive comparison.}
The Steane code with $t=1$ and $R=3$ and the 4.8.8 code of \cref{tab:matrices} with $t=2$ and $R=4$ give Bootstrap no blind spots, and on every input, Bootstrap and Bootstrap$^\mathrm{search}$ have the same output.
An input consists of a round type, a choice of the bits $s_k$ of the recent code blocks that occurs at a round of this type, and one of the $2^{r\abs{\R}}$ tuples of recent syndromes.
For the Steane code, take the rows \texttt{0001111}, \texttt{0110011}, and \texttt{1010101} of $H$ and $L=\texttt{1111111}$; no claim depends on this choice, nor, by \cref{lem:ties}, on the choice of the minimum-weight error vectors that define $D$.
These claims can be verified by enumerating the inputs, as follows.
\begin{enumerate}[label=\textbf{C\arabic*.},ref=C\arabic*]
  \item Discard the inputs on which step~\ref{boot:screen} of \cref{alg:bootstrap} raises an erasure flag.
    On these inputs, both decoders raise an erasure flag and return $D(\sigma_m)$, because no $t$-sparse explanation exists by \cref{lem:screen} and the search is complete (\cref{prop:search}).
  \item Find the remaining inputs with a $t$-sparse explanation by enumerating every $t$-sparse fault, merging errors that have the same effect on the syndromes and the true flip and are contained in the same uniqueness windows.
  \item On each remaining input, compute $\Phi$ by step~\ref{boot:evaluate} of \cref{alg:bootstrap}.
    On every remaining input without a $t$-sparse explanation, $\Phi$ is empty.
  \item Bootstrap therefore has no blind spots on these two codes.
    On every remaining input with a $t$-sparse explanation, both decoders return the true flip of these explanations without an erasure flag, by \cref{thm:direct} for Bootstrap and by \cref{prop:search,lem:sound,thm:flip} for Bootstrap$^\mathrm{search}$.
    On every other remaining input, both decoders raise an erasure flag and return $D(\sigma_m)$.
\end{enumerate}

\section{Fixed sums of flips}
\label{app:short}

This appendix describes a speedup of Bootstrap and proves that it does not change the outputs of Bootstrap (\cref{cor:identical}), so that \cref{thm:direct} still holds.
The speedup first evaluates a few fixed sums of flips $D_K$, the values of the formulas of \cref{def:formula,def:family}.
If these sums are all equal to a value $f$, then every hypothesis at bound $t$ outside a precomputed set $U(\mathcal F)$, which is empty for $t\le4$, has the candidate flip $f$ unless \cref{alg:evaluate} rules it out (\cref{lem:formula}).
\cref{alg:evaluate} then needs to be applied only to the hypotheses in $U(\mathcal F)$ and, starting with $\theta=0$, to the other hypotheses until \cref{alg:evaluate} does not rule out one of them.
If the recent syndromes have a $t$-sparse explanation without $X\otimes Z$ errors on the recent code blocks, then \cref{alg:evaluate} does not rule out $\theta=0$ (\cref{lem:evaluate}), which avoids every condition set, so the fixed sums are all equal (\cref{lem:formula}) and no hypothesis outside $U(\mathcal F)$ other than $\theta=0$ is evaluated.
The notation is that of \cref{app:proof,app:direct}.

\needspace{4\baselineskip}
\paragraph{Formulas.}\leavevmode\par\nopagebreak\vspace{-0.5\baselineskip}
\begin{definition}
  \label{def:formula}
  A \emph{formula} is a list of query sets $K_1,\ldots,K_q$, each with support in a uniqueness window, whose symmetric difference is $\set{m}$.
  The \emph{value} of this formula is $D_{K_1}\oplus\cdots\oplus D_{K_q}$, and its \emph{condition set} is $\Gamma(K_1)\cup\cdots\cup\Gamma(K_q)$.
  A hypothesis $\theta$ \emph{avoids} a set of recent code blocks if $\theta_k=0$ for every code block $k$ of this set.
  For a family $\mathcal F$ of formulas, a hypothesis at bound $t$ is \emph{uncovered} if it avoids the condition set of no formula of $\mathcal F$, and $U(\mathcal F)$ is the set of uncovered hypotheses.
\end{definition}
\begin{lemma}
  \label{lem:formula}
  If a hypothesis $\theta$ at bound $t$ that \cref{alg:evaluate} does not rule out avoids the condition set of a formula, then the query sets of the formula are trusted by $\theta$, and the candidate flip of $\theta$ is the value of the formula.
\end{lemma}
\begin{proof}
  Let $K$ be a query set of the formula, and let $Q$ be a uniqueness window that contains its support.
  Since $\theta$ vanishes outside $\R\subseteq Q$ and on $\Gamma(K)$, and $\gamma_k\le1$ outside $\Gamma(K)$, we have $\sum_k\theta_k\gamma_k\le\theta_Q$, so $\mathrm{ub}_K^\theta\le\mathrm{ub}_t(K,\set{Q};\theta)\le\theta_Q+t-\theta_Q=t$.
  Since step~\ref{eval:weights} of \cref{alg:evaluate} does not rule out $\theta$, $w_K\le\mathrm{ub}_K^\theta\le t$, so $\mathrm{ub}_K^\theta+w_K\le2t$ and $K$ is trusted by $\theta$.
  The rows $(\chi_K,D_K)$ of the query sets of the formula are therefore rows of the matrix $M$ of step~\ref{eval:flips} of \cref{alg:evaluate}, and they sum to $(\chi_{\set{m}},f)$, where $f$ is the value of the formula.
  Since $(0,1)$ does not lie in the row space of $M$, no other vector $(\chi_{\set{m}},f')$ does, so step~\ref{eval:candidate} of \cref{alg:evaluate} returns the candidate flip $f$.
\end{proof}

\needspace{4\baselineskip}
\paragraph{The family of formulas.}\leavevmode\par\nopagebreak\vspace{-0.5\baselineskip}
\begin{definition}
  \label{def:family}
  The family $\mathcal F$ of formulas of measurement round $m$ is defined as follows.
  If $s_m=0$, then $\mathcal F$ consists of the single formula whose only query set is $\set{m}$; the support of $\set{m}$ lies in the code blocks $m-1$, $m$, and $m+1$, and hence in a uniqueness window, since $W\ge4$.
  If $s_m=1$, then $\mathcal F$ starts empty, and the hypotheses $\theta$ at bound $t$ are considered in increasing lexicographic order of $(\theta_a,\ldots,\theta_m)$.
  If $\theta$ lies in $U(\mathcal F)$ for the family $\mathcal F$ built so far and some formula has a condition set that $\theta$ avoids, one such formula is added to $\mathcal F$.
\end{definition}
A formula with a condition set that $\theta$ avoids exists exactly when $\set{m}$ lies in the span over $\F_2$ of the indicator vectors of the query sets $K$ with support in a uniqueness window and with $\theta_k=0$ on $\Gamma(K)$.
Gaussian elimination decides this, and any solution gives a formula.
If $s_m=1$, the family $\mathcal F$ is nonempty, because the first hypothesis $\theta=0$ avoids every condition set and $\set{m}$ is a formula, as for $s_m=0$.
The family $\mathcal F$ and the set $U(\mathcal F)$ depend only on $t$, the round type, and the bits $s_k$, not on the code, and are precomputed.
For $t\le4$, $U(\mathcal F)$ is empty for every round type and every choice of the bits $s_k$ that occurs at a round of this type, which can be verified by running the construction of $\mathcal F$.

\paragraph{The steps and their output.}
The \emph{fixed sums} are the values of the formulas of $\mathcal F$.
The following steps replace step~\ref{boot:evaluate} of \cref{alg:bootstrap}.
Their inputs are the outputs $(D_K,w_K)$ of step~\ref{boot:query} of \cref{alg:bootstrap} and the precomputed family $\mathcal F$ and set $U(\mathcal F)$, and their output is the set $\Phi$.
\begin{enumerate}[label=\textbf{S\arabic*.},ref=S\arabic*]
  \item\label{stepS:formulas} Compute the fixed sums from the flips $D_K$.
    If they are not all equal, compute $\Phi$ by step~\ref{boot:evaluate} of \cref{alg:bootstrap} and go to step~\ref{stepS:set}.
  \item\label{stepS:U} Otherwise, let $f$ be the common value, and let $\Phi_U$ be the set of the candidate flips that \cref{alg:evaluate} returns for the hypotheses of $U(\mathcal F)$.
  \item\label{stepS:exists} If $f\notin \Phi_U$, apply \cref{alg:evaluate} to the hypotheses at bound $t$ outside $U(\mathcal F)$ in turn, starting with $\theta=0$, and stop at the first hypothesis that \cref{alg:evaluate} does not rule out; if there is such a hypothesis, add $f$ to $\Phi_U$.
    Let $\Phi=\Phi_U$.
  \item\label{stepS:set} Use $\Phi$ in step~\ref{boot:return} of \cref{alg:bootstrap}.
\end{enumerate}
\begin{corollary}
  \label{cor:identical}
  For every code, every $t$, every measurement round, every choice of the bits $s_k$, and all values of the recent syndromes, steps~\ref{stepS:formulas} to~\ref{stepS:set} give the same set $\Phi$ as step~\ref{boot:evaluate} of \cref{alg:bootstrap}.
  Hence Bootstrap returns the same flip with either set of steps, and raises an erasure flag with one set exactly when it does with the other.
\end{corollary}
\begin{proof}
  If the fixed sums are not all equal, step~\ref{stepS:formulas} runs step~\ref{boot:evaluate} of \cref{alg:bootstrap}.
  Otherwise, let $f$ be their common value and $\Phi_U$ the set of step~\ref{stepS:U}.
  The set $\Phi$ of step~\ref{boot:evaluate} of \cref{alg:bootstrap} consists of the candidate flips of the hypotheses at bound $t$ that \cref{alg:evaluate} does not rule out, and by \cref{lem:formula}, each of these hypotheses outside $U(\mathcal F)$ has the candidate flip $f$, because it avoids the condition set of some formula of $\mathcal F$.
  Hence $\Phi=\Phi_U\cup\set{f}$ if \cref{alg:evaluate} does not rule out some hypothesis at bound $t$ outside $U(\mathcal F)$, and $\Phi=\Phi_U$ otherwise.
  Step~\ref{stepS:exists} computes exactly this set, because $\Phi_U\cup\set{f}=\Phi_U$ if $f\in\Phi_U$.
\end{proof}

\section{The search for sparse explanations and its cost}
\label{app:pruning}

This appendix specifies the search of Bootstrap$^\mathrm{search}$ (see \cref{sec:search}) and of the search-based fallback decoder (see \cref{sec:fallback}), proves that it is complete, and bounds its cost.
A \emph{search pass} with bound $b$ is the search of step~\ref{step:search} of \cref{alg:search} with $t$ replaced by $b$, so Bootstrap$^\mathrm{search}$ runs a search pass with bound $t$, and the search-based fallback decoder runs one with bound $t+1$.
\cref{prop:search} states that a search pass with bound $b$ finds a $b$-sparse explanation of the recent syndromes exactly when one exists.
The proof of \cref{prop:search} rests on the counting of errors in \cref{lem:counting}.
\cref{prop:search-cost} then bounds the numbers of equivalence classes and of queries to the inner decoder of a search pass by $O(n^{2b})$, and \cref{cor:search-counts} evaluates the bound for the Steane code at $t=1$ and the 4.8.8 color code at $t=2$.

\paragraph{Counting the errors of an explanation.}
The \emph{target set} of an error is the set of its nonzero effective supports that enter the recent syndromes or the predicted flip $\Pi$.
The \emph{listed} coupling errors are those whose target sets contain effective supports on both code blocks of their edge: $\set{z_{k-1},z_k}$, $\set{z_{k-1},x_k}$, and $\set{z_{k-1},z_k,x_k}$ on the edges $(k-1,k)$ with $a+1\le k\le m$, and only $\set{z_m,x_{m+1}}$ on the edge $(m,m+1)$.
A search pass represents a listed coupling error by its target set and by the column of $H$ at the qubit index on which it acts.
For an explanation with only listed coupling errors, $\nu$ in step~\ref{step:search} of \cref{alg:search} is their number.
Subtracting the contributions of the listed coupling errors of the explanation from the signatures $u_k$ and $v_k$ of code block $k$ leaves the \emph{residual} signatures $u'_k$ and $v'_k$, which the single-block errors on code block $k$ produce.
For each code block $k$ of the decoding region, let $c_k$ be the minimum number of single-block errors on code block $k$ that produce its residual signatures, where only $v'_k$ counts at an end code block, code block $m+1$ or, if $a\ge1$, code block $a-1$, because the residual $Z$ signature of an end code block enters neither the recent syndromes nor $\Pi$.
As shown in the proof of \cref{lem:counting}, $c_k=\max\set{w(u'_k),w(v'_k)}$ at a recent code block and $c_k=w(v'_k)$ at an end code block.
\begin{lemma}\label{lem:counting}
  Let $b\ge0$ be an integer, and let $m$ be a measurement round.
  \begin{enumerate}[label=(\roman*)]
    \item\label{counting:listed} For every $b$-sparse explanation, there is a $b$-sparse explanation whose coupling errors are all listed and whose predicted flip $\Pi$ is the same.
    \item\label{counting:exists} Let $\nu$ distinct listed coupling errors and residual signatures $u'_k$ and $v'_k$ for the code blocks $k$ of the decoding region be given.
      Assume that the signatures $u_k$ and $v_k$, obtained by adding the contributions of these coupling errors to the residual signatures, satisfy \cref{eq:syndrome} at every recent code block, and let $c_k$ be defined as above.
      Then a $b$-sparse explanation whose coupling errors are these listed coupling errors and whose residual signatures are $u'_k$ and $v'_k$, except possibly $u'_k$ at the end code blocks of the decoding region, exists if and only if $\nu+\sum_{k\in Q}c_k\le b$ for every uniqueness window $Q$ of measurement round $m$.
  \end{enumerate}
\end{lemma}
\begin{proof}
  For part~\ref{counting:listed}, every coupling error that is not listed, including every one on the edges $(a-2,a-1)$, $(a-1,a)$, and $(m+1,m+2)$, has a target set with effective supports on at most one code block.
  Replace it by a single-block error on that code block with the same target set and qubit index, or delete it if its target set is empty; if the fault already contains this single-block error, delete both.
  This keeps the recent syndromes and the predicted flip.
  It also keeps the explanation $b$-sparse, because a coupling error acts on both code blocks of its edge (see the conventions of \cref{app:proof}), so every uniqueness window that contains the single-block error also contains the coupling error.

  For part~\ref{counting:exists}, we first show that $c_k=\max\set{w(u'_k),w(v'_k)}$ at a recent code block and $c_k=w(v'_k)$ at an end code block, where $u'_k$ is ignored.
  Indeed, $j$ single-block errors produce residual signatures with $w(u'_k)\le j$ and $w(v'_k)\le j$.
  Conversely, minimum-weight vectors $y$ and $y'$ with $Hy=u'_k$ and $Hy'=v'_k$ give $\max\set{\abs{y},\abs{y'}}$ single-block errors that produce $u'_k$ and $v'_k$, each with at most one Pauli $Z$ from $y$ and at most one Pauli $X$ from $y'$.
  As noted after \cref{eq:criterion}, every uniqueness window contains the recent code blocks $a,\ldots,m$, and hence every listed coupling error.
  The number of errors of an explanation in a uniqueness window $Q$ is therefore $\nu$ plus the number of its single-block errors on the code blocks of $Q$, which is at least $\nu+\sum_{k\in Q}c_k$.
  This proves that the condition is necessary.
  If the condition holds, then $c_k$ single-block errors on each code block $k$, constructed as above, and the given listed coupling errors form an explanation with $\nu+\sum_{k\in Q}c_k\le b$ errors in each uniqueness window $Q$.
\end{proof}

\paragraph{The steps of a search pass.}
A search pass with bound $b$ at measurement round $m$ takes the recent syndromes $\sigma_a,\ldots,\sigma_m$, the bits $s_a,\ldots,s_m$, and the inner decoder $(D,w)$, and outputs predicted flips $\Pi$ of $b$-sparse explanations of the recent syndromes.
Let $\mathcal X$ be the set of code blocks whose $X$ signatures $v_k$ enter \cref{eq:flip}: the code blocks $m-1$ and $m+1$ and, if $s_m=1$, code block $m$.
\begin{enumerate}[label=\textbf{E\arabic*.},ref=E\arabic*]
  \item\label{step:alloc} For $\nu=0,1,\ldots,b$ in turn, consider every choice of a multiset of $\nu$ target sets of listed coupling errors and an integer \emph{ceiling} $\bar c_k\ge0$ on $c_k$ for each code block $k$ of the decoding region, such that $\nu+\sum_{k\in Q}\bar c_k\le b$ for every uniqueness window $Q$.
    Such a choice is an \emph{allocation}, and the vector $\bar c$ of its ceilings is its \emph{ceiling vector}.
    Take only the \emph{maximal} ceiling vectors, in which no ceiling can be raised without violating this condition.
    \cref{prop:search} shows that taking only the maximal ceiling vectors suffices.
  \item\label{step:solve} At each code block with $\bar c_k=0$, set both residual signatures to zero, or only $v'_k$ at an end code block of the decoding region.
    The equations \cref{eq:syndrome} of the recent code blocks with $\bar c_k=0$ then form a linear system over $\F_2$.
    The unknowns of this linear system, each in $\F_2^r$, are the residual $X$ signatures of the code blocks with $\bar c_k>0$ and the columns of the listed coupling errors.
    Discard the allocation if this system is inconsistent.
    The unknowns without a pivot after Gaussian elimination of this system are the \emph{free signatures}.
    At each recent code block with $\bar c_k>0$, $u'_k$ then follows from \cref{eq:syndrome} in terms of the unknowns.
  \item\label{step:enumerate} Enumerate the \emph{complete assignments}, which assign values to all free signatures.
    Keep a complete assignment if $w(v'_k)\le\bar c_k$ at every code block $k$ of the decoding region, $w(u'_k)\le\bar c_k$ at every recent code block $k$, and the column of each listed coupling error is a column of $H$.
    Each free residual $X$ signature $v'_k$ takes only the values $\sigma$ with $w(\sigma)\le\bar c_k$, which are the distinct sums of at most $\bar c_k$ columns of $H$, since all other values fail these tests.
    For the same reason, each free column of a listed coupling error takes only the columns of $H$.
  \item\label{step:flip} Each complete assignment that passes these tests gives a $b$-sparse explanation, after deleting any two listed coupling errors with the same target set and column, whose contributions cancel.
    Compute the predicted flip $\Pi$ of \cref{eq:flip} of this explanation from $\sigma_m$ and its $X$ signatures $v_k$ with $k\in\mathcal X$, which include the contributions of the listed coupling errors.
    For the search-based fallback decoder, at $b=t+1$, run over all allocations and complete assignments and collect the predicted flips $\Pi$.
\end{enumerate}

\begin{proposition}[Completeness of a search pass]\label{prop:search}
  Let $b\ge0$ be an integer, and consider a search pass with bound $b$ at measurement round $m$.
  Every complete assignment that passes the tests of step~\ref{step:enumerate} gives a $b$-sparse explanation of the recent syndromes, and step~\ref{step:flip} computes the predicted flip $\Pi$ of this explanation.
  Conversely, for every $b$-sparse explanation of the recent syndromes, some allocation with a maximal ceiling vector has a complete assignment that passes these tests and gives an explanation with the same predicted flip $\Pi$.
  Hence the search pass finds a $b$-sparse explanation exactly when one exists, and the search-based fallback decoder, which runs a search pass with bound $t+1$, collects the predicted flips of all $(t+1)$-sparse explanations.
\end{proposition}
\begin{proof}
  An explanation \emph{respects} an allocation if its coupling errors are all listed and have the target sets of the allocation, and if $c_k\le\bar c_k$ for every code block $k$ of the decoding region, where $c_k$ is computed from the residual signatures of the explanation.

  For the first statement, delete any two listed coupling errors of the complete assignment with the same target set and column, whose contributions cancel; this does not increase $\nu$.
  The remaining listed coupling errors act on the qubit indices of their columns, which are columns of $H$ by the tests.
  With the residual signatures of the complete assignment, they satisfy \cref{eq:syndrome} at every recent code block, by step~\ref{step:solve}.
  The tests give $c_k\le\bar c_k$ for every code block $k$, so $\nu+\sum_{k\in Q}c_k\le b$ for every uniqueness window $Q$ by step~\ref{step:alloc}.
  By part~\ref{counting:exists} of \cref{lem:counting}, a $b$-sparse explanation with these listed coupling errors and residual signatures exists, and its $X$ signatures $v_k$ with $k\in\mathcal X$ are those that step~\ref{step:flip} uses.

  For the second statement, take a $b$-sparse explanation, which by part~\ref{counting:listed} of \cref{lem:counting} we may take to have only listed coupling errors.
  By part~\ref{counting:exists} of \cref{lem:counting}, this explanation respects the allocation with the target sets of its coupling errors and the ceilings $\bar c_k=c_k$.
  Hence the explanation also respects an allocation with a maximal ceiling vector, because there are finitely many ceiling vectors, with entries at most $b-\nu$.
  Since $w(\sigma)=0$ only for $\sigma=0$, the explanation has zero residual signatures at the code blocks with ceiling zero, except possibly $u'_k$ at an end code block.
  So its unknowns solve the system of step~\ref{step:solve} and form a complete assignment that passes the tests of step~\ref{step:enumerate}, because $c_k\le\bar c_k$ for every code block $k$ and a coupling error acts on one qubit index.
  The explanation that step~\ref{step:flip} obtains from this complete assignment has the same $X$ signatures $v_k$ with $k\in\mathcal X$, and hence the same predicted flip $\Pi$.

  The last statement follows from the first two, because the search-based fallback decoder runs over all allocations and complete assignments.
\end{proof}

\paragraph{Equivalence classes and queries.}
At round $m$, let $\mathcal{D}$ be the decoding region, with $\abs{\mathcal{D}}\le R+2$ code blocks, and let $\kappa=\max\set{1,\abs{\mathcal{D}}-W+1}$ be the number of uniqueness windows of $\mathcal{D}$.
As noted after \cref{eq:criterion}, $\kappa\le2$.
Let $P=3\abs{\R}-2$ be the number of target sets of listed coupling errors, three on each edge $(k-1,k)$ with $a+1\le k\le m$ and one on the edge $(m,m+1)$.
For $c\ge0$, let $\Sigma_c=\set{\sigma\in\F_2^r:w(\sigma)\le c}$.

\begin{proposition}
  \label{prop:search-cost}
  Let $b\ge0$ be an integer, and let $A_b$ be the number of complete assignments of a search pass with bound $b$ at measurement round $m$ in which every free signature takes one of the values allowed by step~\ref{step:enumerate}.
  Then the following hold.
  \begin{enumerate}[label=(\roman*)]
    \item\label{cost:leaves} The number $A_b$ satisfies
      \begin{align}
        \label{eq:leaves}
        A_b\le\sum_{\nu=0}^{b}
        \binom{P+\nu-1}{\nu}n^\nu\sum_{\bar c}\prod_{k}\abs{\Sigma_{\bar c_k}},
      \end{align}
      where the inner sum runs over the maximal ceiling vectors $\bar c$ of the allocations with $\nu$ listed coupling errors, and the product runs over the code blocks $k$ of the decoding region.
    \item\label{cost:classes} The search pass examines at most $A_b$ equivalence classes of faults, and $A_b=O(n^{2b})$.
    \item\label{cost:queries} The search pass makes $O(n^{2b})$ queries to the inner decoder.
  \end{enumerate}
  In particular, the search-based fallback decoder, which runs a search pass with bound $t+1$, examines $O(n^{2t+2})$ equivalence classes and makes $O(n^{2t+2})$ queries to the inner decoder.
\end{proposition}
\begin{proof}
  For part~\ref{cost:leaves}, the multisets of $\nu$ listed target sets number at most $\binom{P+\nu-1}{\nu}$.
  Every free signature is a residual $X$ signature $v'_k$ with $\bar c_k>0$ or the column of a listed coupling error, so by step~\ref{step:enumerate}, and since $\abs{\Sigma_c}\ge1$, an allocation with $\nu$ listed coupling errors and ceiling vector $\bar c$ has at most $n^\nu\prod_k\abs{\Sigma_{\bar c_k}}$ complete assignments with the values allowed by step~\ref{step:enumerate}.
  Summing over the allocations gives \cref{eq:leaves}.

  For part~\ref{cost:classes}, a complete assignment of an allocation determines the target sets and columns of the listed coupling errors and the residual $X$ signatures $v'_k$ of all code blocks $k$, which specify an equivalence class of faults (see \cref{sec:search}).
  By step~\ref{step:alloc}, the ceilings of the code blocks of each uniqueness window sum to at most $b-\nu$, so all ceilings sum to at most $\kappa(b-\nu)$, and since $\abs{\Sigma_c}\le\sum_{j\le c}\binom{n}{j}\le(n+1)^c$, each product $n^\nu\prod_k\abs{\Sigma_{\bar c_k}}$ is at most $(n+1)^{\kappa b}\le(n+1)^{2b}$.
  The number of allocations is bounded in terms of $t$ and $b$, because $\abs{\mathcal{D}}\le R+2$, $P\le3R-2$, the ceilings sum to at most $2b$, and $R=R_*(t)$.
  Hence the right side of \cref{eq:leaves} is $O(n^{2b})$.

  For part~\ref{cost:queries}, the search pass queries the inner decoder only in step~\ref{step:enumerate}, at most once for each of its at most $2\abs{\mathcal{D}}+b$ tests at each complete assignment with the values allowed there, and in step~\ref{step:flip}, at most four times for \cref{eq:flip} at each complete assignment that passes these tests.
  It therefore makes at most $(2\abs{\mathcal{D}}+b+4)A_b=O(n^{2b})$ queries, by part~\ref{cost:classes}.
  The statement for the search-based fallback decoder is the case $b=t+1$.
\end{proof}

\begin{corollary}
  \label{cor:search-counts}
  At every measurement round, the number $A_b$ of \cref{prop:search-cost} satisfies $A_1\le137$ for the Steane code at $t=1$ and $A_2\le122{,}407$ for the 4.8.8 color code of \cref{tab:matrices} at $t=2$.
\end{corollary}
\begin{proof}
  If $\kappa=1$, the maximal ceiling vectors of an allocation with $\nu$ listed coupling errors have ceilings that sum to $b-\nu$.
  If $\kappa=2$, the maximal ceiling vectors of an allocation with $\nu$ listed coupling errors have ceilings that sum to some $j\le b-\nu$ on the code blocks shared by the two uniqueness windows and ceiling $b-\nu-j$ at both end code blocks.
  At rounds $m\ge R$, the decoding region has $\abs{\mathcal{D}}=R+2$ code blocks.
  For the Steane code at $t=1$, $(W,R)=(4,3)$ by \cref{eq:geometry}, so $\abs{\mathcal{D}}=5$, $P=7$, and $\kappa=2$.
  With $n=7$ and $\abs{\Sigma_1}=2^3=8$, the terms $\nu=0$ and $\nu=1$ of \cref{eq:leaves} are $3\cdot8+8^2$ and $7\cdot7$, which sum to $137$.
  For the 4.8.8 code at $t=2$, $(W,R)=(5,4)$, so $\abs{\mathcal{D}}=6$, $P=10$, and $\kappa=2$.
  In addition, $n=17$, $\abs{\Sigma_1}=18$, and $\abs{\Sigma_2}=116$, which can be verified by enumerating the sums of at most two columns of $H$ in \cref{tab:matrices}.
  The terms $\nu=0,1,2$ of \cref{eq:leaves} are then $116^2+4\cdot18^3+4\cdot116+6\cdot18^2$, $10\cdot17\cdot(18^2+4\cdot18)$, and $55\cdot17^2$, which sum to $122{,}407$.
  The decoding regions of the rounds $m<R$ start at code block $0$ and have $\abs{\mathcal{D}}=m+2\le R+1$ code blocks, so they form a single uniqueness window.
  The right side of \cref{eq:leaves} then does not decrease with $\abs{\mathcal{D}}$, since $P$ grows with $\abs{\mathcal{D}}$ and a ceiling vector extended by a zero ceiling keeps its product, as $\abs{\Sigma_0}=1$.
  The largest of these decoding regions, with $\abs{\mathcal{D}}=R+1$ and $P=3R-2$, therefore gives the largest bound, $4\cdot8+7\cdot7=81$ for the Steane code and $5\cdot116+10\cdot18^2+10\cdot17\cdot5\cdot18+55\cdot17^2=35{,}015$ for the 4.8.8 code, which are below the bounds $137$ and $122{,}407$ of the rounds $m\ge R$.
\end{proof}

\section{Guarantees and costs of Bootstrap\texorpdfstring{$^+$}{+}}
\label{app:plus-proofs}

This appendix proves the guarantees of Bootstrap$^+$ stated in \cref{app:plus}, and ends with the cost of Bootstrap$^+$.
If Bootstrap$^+$ returns a bit, every $(t+1)$-sparse explanation of the recent syndromes has this bit as its true flip, and if Bootstrap$^+$ reports that no $(t+1)$-sparse explanation exists, none exists.
The appendix first extends the weight bounds of \cref{lem:bounds} to every bound $b\ge t$ (\cref{lem:bounds-b}).
It then proves that the flips of query sets accepted by a hypothesis at a bound $b$ (see \cref{def:accepted}) are correct for any $b$-sparse explanation described by the hypothesis (\cref{lem:accepted}).
Next, it extends the screening of \cref{lem:screen} to every bound $b\ge t$ (\cref{prop:screen}).
The guarantee of Bootstrap$^+$ follows from \cref{prop:screen} at bound $t+1$ and from \cref{prop:ruleB}, which concerns the evaluation of hypotheses at a general bound $b$.
The notation is that of \cref{app:direct}.

\paragraph{Weight bounds and accepted query sets at a bound $b$.}
For an integer $b\ge t$, a hypothesis $\theta$ at bound $b$, and a query set $K$, the bound $\mathrm{ub}_K^{\theta,b}$ of \cref{def:accepted} is the minimum of $\mathrm{ub}_b(K,C;\theta)$ of \cref{eq:countbound} over the covers $C$ of $K$, so that $\mathrm{ub}_K^{\theta,t}=\mathrm{ub}_K^\theta$, and $\mathrm{lb}_K^{\theta,b}$ is given by \cref{eq:lb} with $\mathrm{ub}_K^{\theta,b}$ in place of $\mathrm{ub}_K^\theta$.
\begin{lemma}
  \label{lem:bounds-b}
  Let $b\ge t$, let $F$ be a $b$-sparse explanation of the recent syndromes, and let $\theta=\theta(F)$.
  Then $\abs{\zeta_K(F)}\le\mathrm{ub}_K^{\theta,b}$ and $\mathrm{lb}_K^{\theta,b}\le w_K\le\mathrm{ub}_K^{\theta,b}$ for every query set $K$.
\end{lemma}
\begin{proof}
  The proof of \cref{lem:bounds} uses $t$ only through the bound $t-\theta_Q$ on the number of errors other than the $X\otimes Z$ errors of $\theta$ in a uniqueness window $Q$, which becomes $b-\theta_Q$.
\end{proof}
\begin{lemma}
  \label{lem:accepted}
  Let $b\ge t$, and let $F$ be a $b$-sparse explanation of the recent syndromes.
  Then the flip $D_K$ of every query set $K$ accepted by $\theta(F)$ at bound $b$ is correct for $F$.
  Consequently, every sum of rows $(\chi_K,D_K)$ of query sets $K$ accepted by $\theta(F)$ at bound $b$ has the form $(\chi_J,L\cdot\zeta_J(F))$ for some $J\subseteq\R$.
\end{lemma}
\begin{proof}
  By \cref{lem:bounds-b} and since $K$ is accepted, $\zeta_K(F)$ is a vector with syndrome $\sigma_K$ and weight less than $\bar w(\sigma_K)$, so $L\cdot\zeta_K(F)=D_K$ by the definition of $\bar w$.
  The second statement follows from the first by linearity, as in part~\ref{trusted:sum} of \cref{lem:trusted}.
\end{proof}

\paragraph{Screening at a bound $b$.}
For $b\ge t$, \emph{$b$-sparse} fault configurations and bound vectors \emph{maximal at bound $b$} are defined as in \cref{def:config,def:bound} with $b$ in place of $t$.
\begin{proposition}
  \label{prop:screen}
  Let $b\ge t$.
  If no maximal bound vector $g$ at bound $b$ satisfies $w_K\le g_K$ for every query set $K$, then the recent syndromes have no $b$-sparse explanation.
\end{proposition}
\begin{proof}
  The proof of \cref{lem:screen} applies with $b$ in place of $t$.
\end{proof}

\paragraph{The rule at a bound $b$.}
For $b\ge t$, \emph{rule $B_b$} consists of steps~\ref{plus:evaluate} and~\ref{plus:return} of \cref{alg:plus}, with the bound $b$ in place of $t+1$.
It applies \cref{alg:evaluate} to every hypothesis $\theta$ at bound $b$, with $\mathrm{ub}_K^{\theta,b}$ and $\mathrm{lb}_K^{\theta,b}$ in place of $\mathrm{ub}_K^\theta$ and $\mathrm{lb}_K^\theta$, and with the query sets accepted by $\theta$ at bound $b$ in place of those trusted by $\theta$.
In these terms, after step~\ref{plus:query} of \cref{alg:plus}, Bootstrap$^+$ is step~\ref{plus:screen}, the test of \cref{prop:screen} at bound $t+1$, followed by rule $B_{t+1}$.
\begin{proposition}
  \label{prop:ruleB}
  Let $b\ge t$.
  If rule $B_b$ reports that no $b$-sparse explanation exists, then the recent syndromes have no $b$-sparse explanation.
  If rule $B_b$ returns a bit $f$, then every $b$-sparse explanation of the recent syndromes has the true flip $L\cdot\zeta_m=f$.
\end{proposition}
\begin{proof}
  Let $F$ be a $b$-sparse explanation, and let $\theta=\theta(F)$, a hypothesis at bound $b$.
  By \cref{lem:bounds-b}, $\mathrm{lb}_K^{\theta,b}\le w_K\le\mathrm{ub}_K^{\theta,b}$ for every query set $K$, so step~\ref{eval:weights} of \cref{alg:evaluate} does not rule out $\theta$.
  By \cref{lem:accepted}, every sum of the rows $(\chi_K,D_K)$ of the query sets accepted by $\theta$ at bound $b$ has the form $(\chi_J,L\cdot\zeta_J(F))$.
  Hence $(0,1)$ is not such a sum, and rule $B_b$ does not rule out $\theta$.
  For the same reason, if $\theta$ has a candidate flip, then this candidate flip is $L\cdot\zeta_m(F)$.
  So rule $B_b$ does not report that no $b$-sparse explanation exists, and if it returns a bit $f$, then $\theta$ has a candidate flip by step~\ref{plus:return} of \cref{alg:plus}, so $f$ is the candidate flip of $\theta$, which is $L\cdot\zeta_m(F)$.
\end{proof}

\paragraph{Precomputation and cost.}
Apart from the queries to the extended inner decoder, Bootstrap$^+$ performs the steps of \cref{alg:plus} on the numbers computed in its offline step, as Bootstrap does at bound $t$, so its number of primitive operations is bounded by a function of $t$, as for Bootstrap in \cref{app:direct}.

\section{Open technical questions}
\label{app:open}

This appendix states open questions about Bootstrap, each with what the paper proves about it and, where one is known, a starting point.
They concern, in order, tests from the outputs of the inner decoder that flag blind spots, proving the existence of a $t$-sparse explanation from the error vectors of the inner decoder, the contribution of blind spots to the probability of a wrong flip, the most likely true flip at leading order in $p$, decoding more measurement rounds with Bootstrap$^+$, and the runtime of Bootstrap and of Bootstrap$^+$.
Broader directions are discussed in \cref{sec:discussion}, and the notation is that of \cref{app:direct,app:short,app:plus-proofs}.

\paragraph{Tests from the outputs of the inner decoder.}
For some codes, no test that uses only the outputs $(D_K,w_K)$ can flag every blind spot without also flagging a round with a $t$-sparse explanation, as the pair of 6.6.6 inputs of \cref{app:direct} shows.
One could add two tests that use the outputs $\bar w(\sigma_K)$ of the extended inner decoder (see \cref{app:plus}).
The first test raises an erasure flag exactly when every hypothesis that has a candidate flip in step~\ref{boot:evaluate} of \cref{alg:bootstrap} is ruled out by step~\ref{eval:flips} of \cref{alg:evaluate} with the query sets accepted by the hypothesis at bound $t$ in place of the query sets trusted by the hypothesis.
The second test applies steps~\ref{plus:screen} to~\ref{plus:return} of \cref{alg:plus} and raises an erasure flag if these steps report that no $(t+1)$-sparse explanation exists or return a flip other than the flip returned by Bootstrap.
On the $\params{19,1,5}$ 6.6.6 color code with $t=2$, neither test raises an erasure flag on any blind spot of Bootstrap that a fault of three errors produces at a bulk round, which can be verified by enumerating these faults.
Which further outputs of the inner decoder let a test decide whether a $t$-sparse explanation exists, without a search over faults, and with how many operations?
Can it be shown for a given code that the outputs $(D_K,w_K)$, with or without further outputs, decide existence, without enumerating the $2^{r\abs{\R}}$ inputs of each round type and choice of the bits $s_k$?

\paragraph{Proving existence from the stored error vectors.}
Since the outputs $(D_K,w_K)$ do not suffice for some codes, the inner decoder could provide more information.
If the inner decoder also returns the minimum-weight error vector $e_\sigma$ for every queried syndrome $\sigma$, a decoder that stores these error vectors could assemble a candidate fault from the stored error vectors of a few query sets.
The decoder that stores the error vectors could then check the candidate fault by recomputing the syndromes $\sigma_a,\ldots,\sigma_m$ from the candidate fault and counting the errors of the candidate fault in each uniqueness window.
A successful check proves that a $t$-sparse explanation exists.
Hence the following variant of Bootstrap has the same output as Bootstrap$^\mathrm{search}$ on every round: the variant returns the output of Bootstrap on every round on which the check succeeds, and the output of Bootstrap$^\mathrm{search}$ on every other round.
The check is essential, because the error vectors returned for different query sets need not come from a single fault.
Let $\theta$ be a hypothesis at bound $t$ that step~\ref{eval:weights} of \cref{alg:evaluate} does not rule out.
Then the stored error vector of a query set $K$ has weight at most $\mathrm{ub}_K^\theta$.
If, in addition, the recent syndromes have a $t$-sparse explanation, then $\set{m}$ is the symmetric difference of query sets trusted by $\theta$ (\cref{thm:single}).
A starting point is therefore to assemble the candidate fault from the stored error vectors of the query sets $\set{k}$ with $k\in\R$ and of query sets trusted by a hypothesis $\theta$ that step~\ref{eval:weights} of \cref{alg:evaluate} does not rule out.
The candidate fault could be assembled, for example, by solving the syndrome equations of \cref{eq:syndrome} code block by code block from code block $a$.
For which codes and rounds does such a construction succeed on every round with a $t$-sparse explanation, with a number of queries to the inner decoder and of operations on syndromes and stored error vectors that depends only on $t$?

\paragraph{The contribution of blind spots.}
Blind spots occur with probability $O(p^{t+1})$ (see \cref{sec:guarantees}), and this paper gives no sharper estimate of their contribution to the coefficient of $p^{t+1}$ in the probability of a wrong flip without an erasure flag.
Fix a measurement round $m$ and a choice of the bits $s_k$.
If the errors $\xi$ occur independently with probabilities $q_\xi p+O(p^2)$, the contribution is the sum of $\prod_{\xi\in F}q_\xi$ over the faults $F$ that consist of $t+1$ errors, all of which act on the decoding region, and whose syndromes have no $t$-sparse explanation and on which Bootstrap returns a flip other than $L\cdot\zeta_m(F)$ without an erasure flag.
For a given code, this sum can be computed by enumerating these faults and deciding with the search of \cref{sec:search} whether their syndromes have a $t$-sparse explanation.
The sum can be compared with the analogous sum over the faults $F$ that consist of $t+1$ errors and whose syndromes have a $t$-sparse explanation with a true flip other than $L\cdot\zeta_m(F)$, on which Bootstrap returns the wrong flip.
Is there a sharper bound on this contribution in terms of the code, for example its numbers of vectors $y$ with $Hy=0$ and $L\cdot y=1$ of weight close to $d$, or a family of codes with unbounded $t$ on which Bootstrap has no blind spots, unlike the family of triangular 6.6.6 color codes, whose $\params{19,1,5}$ member has blind spots at $t=2$ (see \cref{app:direct})?

\paragraph{Leading order in $p$.}
As noted in \cref{sec:discussion}, the true flip of the $t$-sparse explanations need not be the more likely true flip.
In the noise model of \cref{sec:dem}, each Pauli of a CZ gate has probability $p/15$.
As a simplification of this noise model, assume that every error occurs independently with the same probability $p$.
An explanation is here a set of distinct errors of the simplified noise model.
On each code block, these errors are the single-block errors $X_i$, $Y_i$, and $Z_i$ for every qubit $i$ and, for all qubits $i\ne j$, the $X\otimes Z$ error with its Pauli $X$ on qubit $i$ and its Pauli $Z$ on qubit $j$.
On each physical CZ gate between consecutive code blocks, each of the $15$ two-qubit Paulis is a separate error, including on the CZ gates between code blocks $a-2$ and $a-1$.
When counting, distinct errors with the same effect on the syndromes and the true flip may be grouped only if their multiplicities are kept.
For an input and a bit $f$, let $n_f$ be the least number of errors of a fault that explains the recent syndromes and has the true flip $f$, and let $N_f$ be the number of such faults with $n_f$ errors.
The joint probability of the recent syndromes and the true flip $f$ then has the leading term $N_fp^{n_f}$.
If Bootstrap returns $f$, the other true flip is more likely for small enough $p$ if $n_{1\oplus f}<n_f$, or if $n_{1\oplus f}=n_f$ and $N_{1\oplus f}>N_f$.
The first case can occur because the bound $t$ applies to each uniqueness window and not to the total number of errors.
For example, take the 4.8.8 code of \cref{tab:matrices} with $t=2$ and $R=4$, and a bulk round $m\ge6$ with $(s_{m-3},\ldots,s_m)=(1,0,0,1)$ and $(\sigma_{m-3},\ldots,\sigma_m)=(2,0,0,4)$, with syndromes written as integers as in \cref{tab:matrices}.
The single-block errors $X_1$ and $X_{13}$ on code block $m-4$ and $X_6$ and $X_{16}$ on code block $m+1$ form a $2$-sparse explanation with the true flip $0$, so Bootstrap returns $f=0$.
One can verify by enumerating the explanations that $n_0=4$ and $n_1=3$.
The second case also occurs: with the same bits and $(\sigma_{m-3},\ldots,\sigma_m)=(4,0,0,16)$, the single-block errors $X_0$ and $X_3$ on code block $m-4$ and $X_1$ and $X_4$ on code block $m+1$ form a $2$-sparse explanation with the true flip $0$, which Bootstrap returns.
But $n_0=n_1=3$, with $N_0=20$ and $N_1=36$.
Can a test from the outputs $(D_K,w_K)$ recognize such inputs without flagging any input whose syndromes have an explanation with at most $t$ errors in total, and what would a later stage that weighs explanations by their probabilities need in order to decide them?

\paragraph{Decoding more rounds with Bootstrap$^+$.}
At the bound $t+1$, two $(t+1)$-sparse explanations of the same syndromes can have different true flips, so rule $B_{t+1}$ reports that the $(t+1)$-sparse explanations may have different true flips on some rounds.
Rule $B_{t+1}$ also makes this report on some inputs on which every $(t+1)$-sparse explanation has the same true flip.
For example, for the 4.8.8 code with $t=2$ and $R=4$ at a bulk round $m\ge6$ with $(s_{m-3},\ldots,s_m)=(1,1,1,1)$ and $(\sigma_{m-3},\ldots,\sigma_m)=(32,32,112,0)$, no $2$-sparse explanation exists, the input passes the test of \cref{prop:screen} at bound $3$, and rule $B_3$ reports that the $3$-sparse explanations may have different true flips, although every $3$-sparse explanation has the true flip $0$, for example the three single-block errors $X_1$ on code block $m-3$ and $Z_8$ and $Z_{13}$ on code block $m-1$.
Rule $B_3$ makes this report because it does not rule out the hypothesis with $\theta_m=2$ and $\theta_k=0$ otherwise, which has no candidate flip.
The statements about explanations can be verified by a computation that groups the errors by their effect on the syndromes and the true flip and by the uniqueness windows that contain them, which suffices because two errors of the same group cancel, and that tests, for each bound $b\in\set{2,3}$ and each true flip, whether some set with at most $b$ errors in each uniqueness window produces the input.
Can further query sets or tighter bounds make the rule decide more of the inputs on which every $(t+1)$-sparse explanation has the same true flip?
Possible starting points are tighter weight bounds that use the structure of the errors on the code blocks $m-1$, $m$, and $m+1$, and, for each hypothesis $\theta$, query sets that are not accepted by $\theta$ at bound $t+1$ but whose flips are correct for every $(t+1)$-sparse explanation $F$ with $\theta(F)=\theta$.

\paragraph{Runtime.}
How do the numbers of formulas and of uncovered hypotheses of the family $\mathcal F$ of \cref{app:short} grow with $t$, compared with the number of hypotheses at bound $t$?
Is there an analogue of the fixed sums of \cref{app:short} for rule $B_{t+1}$ that preserves its output?
Can the output of Bootstrap be computed with a number of operations polynomial in $t$, apart from forming the sums $\sigma_K$ and querying the inner decoder?

\clearpage
\section*{Disclaimer}

This paper was prepared for informational purposes with contributions from the Global Technology Applied Research center of JPMorgan Chase \& Co.
This paper is not a product of the Research Department of JPMorgan Chase \& Co. or its affiliates.
Neither JPMorgan Chase \& Co. nor any of its affiliates makes any explicit or implied representation or warranty and none of them accept any liability in connection with this paper, including, without limitation, with respect to the completeness, accuracy, or reliability of the information contained herein and the potential legal, compliance, tax, or accounting effects thereof.
This document is not intended as investment research or investment advice, or as a recommendation, offer, or solicitation for the purchase or sale of any security, financial instrument, financial product or service, or to be used in any way for evaluating the merits of participating in any transaction.

\end{document}